\documentclass{article}

\usepackage{arxiv}

\usepackage{amsfonts}       
\usepackage{amsmath}
\usepackage{amsthm}
\usepackage{graphicx}
\usepackage{mathptmx} 

\usepackage[utf8]{inputenc} 
\usepackage[T1]{fontenc}    
\usepackage{hyperref}       
\usepackage{url}            
\usepackage{booktabs}       
\usepackage{nicefrac}       
\usepackage{microtype}      
\usepackage{cleveref}       
\usepackage{lipsum}         
\usepackage{graphicx}
\usepackage{natbib}
\usepackage{doi}

\usepackage{enumerate}
\usepackage{tabularx,multirow,booktabs}
\usepackage[misc]{ifsym}
\usepackage{amssymb, latexsym}
\usepackage{multicol}
\usepackage{caption}
\usepackage{color}
\usepackage{multicol}
\usepackage{float}
\usepackage{subfigure}
\usepackage{subcaption}
\usepackage{url}
\usepackage{bbm}
\usepackage{tabularx}
\usepackage{xcolor}
\usepackage{grffile}
\usepackage[english]{babel}
\usepackage{hyperref}
\usepackage{tikz}
\usepackage{verbatim}
\usepackage{algorithm}
\usepackage{algpseudocode}
\usepackage{enumitem}
\usepackage{xr-hyper}
\usepackage{xr}

\newtheorem{Theorem}{Theorem}
\newtheorem{Proposition}{Proposition}
\newtheorem{Lemma}{Lemma}
\newtheorem{Corollary}[Theorem]{Corollary}
\newtheorem{Remark}{Remark}
\newtheorem{Assumption}{Assumption}

\newcommand{\N}{\mathbb{N}}
\newcommand{\Z}{\mathbb{Z}}

\newcommand{\R}{\mathbb{R}}

\newcommand{\E}{\mathbb{E}}

\newcommand{\ra}{\rightarrow}
\newcommand{\norm}[1]{\lVert #1 \rVert}	

\definecolor{crimson}{RGB}{220, 20, 60}

\title{Variogram-based probabilistic forecast with mixed moving average fields}

\newif\ifuniqueAffiliation
\uniqueAffiliationtrue

\author{ \href{https://orcid.org/0009-0004-3204-2886}{\includegraphics[scale=0.06]{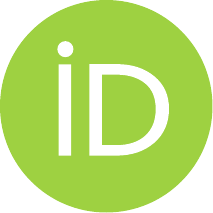}\hspace{1mm}Leonardo~Bardi}\\
	Department of Mathematics\\
	TU Chemnitz\\
	Chemnitz, 09126 \\
	\texttt{leonardo.bardi@mathematik.tu-chemnitz.de} \\
	\And
	\href{https://orcid.org/0000-0003-4732-6545}{\includegraphics[scale=0.06]{orcid.pdf}\hspace{1mm}Imma Valentina~Curato} \\
	Department of Mathematics\\
	TU Chemnitz\\
	Chemnitz, 09126 \\
	\texttt{imma-valentina.curato@mathematik.tu-chemnitz.de} \\
	\And
	\href{https://orcid.org/0009-0005-3492-2219}{\includegraphics[scale=0.06]{orcid.pdf}\hspace{1mm}Lorenzo~Proietti} \\
	Department of Mathematics\\
	TU Chemnitz\\
	Chemnitz, 09126 \\
	\texttt{lorenzo.proietti@mathematik.tu-chemnitz.de} \\
}

\renewcommand{\headeright}{Variogram-based probabilistic forecast with mixed moving average fields}
\renewcommand{\undertitle}{}
\renewcommand{\shorttitle}{}

\hypersetup{
pdftitle={Variogram-based probabilistic forecast with mixed moving average fields},
pdfsubject={stat.ME, stat.AP, stat.ML, math.PR},
pdfauthor={Leonardo~Bardi, Imma Valentina~Curato, Lorenzo~Proietti},
pdfkeywords={{Spatio temporal data,  Variogram, Weighted least squares estimator, Probabilistic forecast},
}}

\begin{document}
\maketitle

\begin{abstract}
	Mixed moving average fields (MMAF, in short) constitute a highly adaptable framework for modelling spatio-temporal data and underlie the design of a novel probabilistic forecast methodology called MMAF-guided learning. The latter employs a PAC-Bayesian generalisation bound to train an ensemble of stochastic feed-forward neural networks using a specific sequence of input-output pairs extracted under the assumption that an MMAF is the data-generating process. Such an assumption has as a consequence the introduction in the learning algorithm of the fields' spatio-temporal dependence, which can be analysed without specifying a data distribution, and of a causal structure based on a cone-shaped ambit set. Since the methodology relies on estimating these latter quantities, a novel variogram-based weighted least squares estimator is proposed to enable the application of MMAF-guided learning to 2D and 3D raster datasets. Asymptotic properties of the proposed estimators are proven also in the special case of spatio-temporal Ornstein-Uhlenbeck processes. In this setting, the forecasting methodology is then tested on a 2-meter temperature raster dataset from ERA5 over a portion of the Amazon rainforest.
\end{abstract}

\keywords{Spatio temporal data \and Variogram \and Weighted least squares estimator \and Probabilistic forecast}

\section{Introduction}
\label{sec:1}
Analysing spatio-temporal data is a common approach for addressing forecasting tasks in a broad range of applications, including environmental and weather monitoring \citep{AGR20}, traffic modelling \citep{YYZ18}, medical screening \citep{KLN24}, finance \citep{LHY23}, video and image processing \citep{SCW15, WLW17}. Such data are typically characterised by a distribution with an unknown spatio-temporal dependence structure and result from a complex dynamical system. A trustworthy methodology that provides uncertainty quantification for such tasks is therefore crucial for practitioners, experts, and decision makers.

Traditional weather forecasting, since the early advances dating back to 1954 \cite{NWP54}, relies on numerical weather prediction (NWP) algorithms that take available atmospheric states as initial conditions for a discretised Navier-Stokes equation and determine predicted future states by numerically solving it. By perturbing the initial conditions, an estimate of the model's predictive distribution can be provided in the form of ensemble forecasts. Among the global- and local-scale NWP models, the Ensemble Prediction System (ENS) of the European Centre for Medium-Range Weather Forecasts (ECMWF) is considered the gold standard and is globally accepted as a common benchmark.

With the surge of LLMs and deep learning advances, the weather forecasting community has made substantial contributions, with purely data-driven models that outperform established NWP benchmarks in terms of accuracy and forecasting runtime: \citep{GraphCast,aifs,fuxi} are only a shortlist of AI models which are nowadays commonly used by consumers, enterprises and operational weather centres.

Kriging is a geostatistical interpolation method, introduced by \cite{K51} and formalised by \cite{Matheron63}, that provides the best linear unbiased predictor (BLUP) of a spatial random field at unobserved locations. The prediction at a new location is a weighted average of the observations, where the weights are chosen to minimise the mean squared prediction error while ensuring unbiasedness. These weights depend on the spatio-temporal dependence structure of the field, which is described by the variogram and is typically estimated from the data by fitting a parametric model. Besides the point prediction, kriging provides a measure of the associated uncertainty, the kriging variance. Owing to these properties, it is widely used in meteorology to interpolate station measurements onto regular grids \cite{C93}. The methodology strongly assumes that the data are Gaussian distributed, leveraging the fact that once the spatio-temporal variogram is known, the corresponding Gaussian random field describes the data's dependence structure well enough.

In response to these breakthroughs, the demand for meaningful uncertainty quantification in spatio-temporal inference has become a primary focus \citep{lerch_trust,ziegel_trust}. A comprehensive methodology that inherently accounts for this is therefore essential and can be found, for example, in \cite{BCP26}. Here, the authors develop MMAF-guided learning, a methodology where an ad hoc generalisation guarantee, namely a novel PAC-Bayesian bound for mixed moving average fields, shapes the model training; the latter consists of a simple Stochastic Feed-forward Neural Network (SFNN), tuned to provide causal forecasts at a fraction of the runtime and resource consumption, even with respect to state-of-the-art AI models. MMAF-guided learning stands out for its strong causal interpretation, where every spatio-temporal location is influenced by values selected according to a cone-shaped geometry. This geometry is part of the feature design, based on the assumption that the data are generated by an MMAF, whose parameter estimation is an integral part of the methodology. This assumption helps model the autocorrelation function without imposing a choice of data distribution. The latter, however, is not meant to replace modern weather prediction frameworks or compete in the current benchmarking race. It is rather a tool capable of providing reliable medium-to-long-range forecasts in a short time, without even the need for recalibration with the standard post-processing routines. 

The main purpose of this paper is to present a novel statistical estimator that incorporates both temporal and spatial variograms to extend MMAF-guided learning to 3D raster datasets and therefore enable probabilistic forecasting for such datasets. The parameters are used to estimate the decay rate of the theta-lex coefficients of the MMAF \citep{mmafGL} and to design the training sequence, leading to an approach different from kriging. Our approach overcomes the Gaussianity assumption, opening a wider range of possibilities for modelling the data's stochasticity, and it requires only information on the spatial variogram, which is easier to determine and requires fewer assumptions. The trade-off is that in MMAF-guided learning no access to the predictive distribution is granted, but in \cite{BCP26} the authors show empirically that a simple SFNN, trained with a specific sequence of features extracted from the dataset and by taking into account the decay rate of theta-lex coefficients of the MMAF, can give an approximation of the predictive distribution.

The paper is organised as follows. In Sect. \ref{sec:2}, the modelling assumptions, with a focus on the definition of the data-generating processes and their properties, the novel statistical estimator, together with the main theorems that ensure the asymptotic results, are presented. In Sect. \ref{sec:3}, the feature extraction routine is explained. Section \ref{sec:4} proposes an empirical study showing that the novel statistical estimator is suitable for MMAF-guided learning, with an application for 2mT temperatures from ERA5 over a portion of the Amazon rainforest in both the 2D and 3D cases. Section \ref{sec:5} summarises the conclusions of this work. The detailed proofs of the theoretical results presented in the paper can be found in the supplementary material.

\section{Modeling assumptions}
\label{sec:2}

\label{sec:2.1}
A raster dataset is an observed spatio-temporal dataset $(\tilde{Z}_t(x))_{(t,x) \in \mathbb{T}_0\times\mathbb{L}_0}$, where $\mathbb{L}_0\subset\R^d$ is a regular lattice of $\R^d$ and $\mathbb{T}_0=\{t_0, t_0+1, ..., t_0+N\}\subset\R$, with $N\in\N$. The reader is referred to Sect. \ref{sec:3} for further considerations on $\mathbb{T}_0 \times \mathbb{L}_0$. In this work, it is assumed that the data are generated by a sum of a deterministic function $\mu:\R\times\R^d \rightarrow \R$ and a zero-mean mixed moving average field (MMAF, in short) $\textbf{Z}=(\textbf{Z}_t(x))_{(t,x)\in\R\times\R^d}$, that is
\begin{equation}
	\label{Ztrend}
	\tilde{\textbf{Z}}_t(x) = \mu_t(x)+\textbf{Z}_t(x).
\end{equation}
Consequently, if measurement errors are present, they are indistinguishable from the stochastic signal $\textbf{Z}_t(x)$ present in the data. 

Consider $I:=H\times\R\times\R^d$, where $H\subset\R$, denote by $\mathcal{B}(I)$ the Borel $\sigma$-algebra of $I$, and let $\mathcal{B}_b(I)$ the restriction to all its Lebesgue bounded sets. A family of $\R$-valued random variables $\Lambda=\left\{\Lambda(B) : B\in\mathcal{B}_b(I)\right\}$, defined on a complete probability space $(\Omega,\mathcal{F},\mathbb{P})$, is called L\'evy basis on $(I,\mathcal{B}_b(I))$ if it is an independently scattered and infinitely divisible random measure on $(I,\mathcal{B}_b(I))$. In the following, the quadruplet $(\gamma,\sigma^2,\nu,\pi)$ is associated with a L\'evy basis homogeneous in space and time and factorizable. Specifically, $\gamma\in\R$, $\sigma^2>0$, $\nu$  is a L\'evy measure on $\R$ and $\pi$ a probability measure on $H$, see \citep{S13} for a comprehensive discussion. Throughout the rest of the work, $\Lambda^\prime$ is the L\'evy process associated with the triplet $(\gamma,\sigma^2,\nu)$, and we recall that Theorem 25.3 of \citep{S13} express the moments of $\Lambda^\prime$ using equivalent conditions on the L\'evy triplet $(\gamma,\sigma^2,\nu)$.

Let $f:H\times\R\rightarrow\R$ be a $\mathcal{B}(H\times\R)$-measurable function and $\{A_t(x)\subset\R\times\R^d \, : \, (t,x)\in\R\times\R^d\}$ a family of ambit sets \citep{Ambit}. Then the stochastic integral
\begin{equation}
	\label{def:mmaf}
	\textbf{Z}_t(x)=\int_H \int_{A_t(x)} f(A,t-s,x-\xi) \, \Lambda(dA,ds,d\xi) \qquad \forall (t,x)\in\R\times\R^d,
\end{equation}
is stationary and its distribution is infinitely divisible. We call the $\mathbb{R}$-valued random field $\textbf{Z}$ an (influenced) Mixed Moving Average Field and $f$ is its kernel function. Note that, on a technical level, this stochastic integral is well defined in the sense of \cite{RR1989}. Note that the L\'evy triplet of $\textbf{Z}$ differs from that of $\Lambda^\prime$, as shown in Theorem 3.3 of \citep{CSS20}.

Following \cite{BNS04} and \cite{Ambit}, this work considers a specific family of ambit sets. For $c>0$ and $(t,x)\in\R\times\R^d$,  it is assumed that the ambit sets have a specific form, that is
\begin{equation}
	\label{ass_light}
	A_t(x) := \big\{(s,\xi)\in\R\times\R^d: s\leq t \,\, \wedge\,\, \|x-\xi\| \leq c |t-s|  \big\}.
\end{equation}

The MMAF has a causal interpretation, which is related to the ambit set definition, and the set $A_t(x)$ corresponds to what is called a past cone of influence. By using an MMAF as the underlying model, it is implicitly assumed that the following sets
\begin{equation}
	\label{lightcone2}
	l(t,x)=\{\textbf{Z}_s(\xi): (s,\xi) \in A_t(x) \setminus (t,x) \}, \qquad \forall \, (t,x)\in\R\times\R^d,
\end{equation}
describes the values of the field that directly influence the determination of $\textbf{Z}_t(x)$. The causal relationship between the space-time points described above can be inferred by estimating the constant $c$ from the observed raster data, interpreted as the speed of information propagation in the physical system under analysis. The causality concept used in the paper can be framed within the potential outcome framework described in \cite{Rubin}.

By restricting the choice of the kernel function to the exponential family and dropping the dependence on the spatial variable, it is possible to define two main MMAF models: the spatio-temporal Ornstein-Uhlenbeck random field and its mixed version, which are going to be used to showcase our estimation and probabilistic forecasting strategy.

The spatio-temporal Ornstein-Uhlenbeck random field (STOU, in short) is an $\R$-valued MMAF defined on $(\Omega,\mathcal{F},\mathbb{P})$ as follows.
\begin{equation}
	\label{def:stou}
	\textbf{Z}_t(x):=\int_{A_t(x)} \exp(-A (t-s)) \, \Lambda(ds,d\xi), \qquad \forall \, (t,x)\in\R\times\R^d,
\end{equation}
where $\Lambda=\{\Lambda(B), B\in \mathcal{B}_b(I)\}$ is a L\'evy bases on $\R\times\R^d$, $A\in\R_+$ and $A_t(x)$ is an ambit set. The STOU is a stationary and Markovian random field. Moreover, this class of fields admits non-separable autocovariances, which are desirable in practice, and it is isotropic, see \citep{MSTOU}.

The mixed spatio-temporal Ornstein-Uhlenbeck random field (MSTOU, in short) is defined by mixing the parameter $A$ in the definition of the STOU random field. It is assumed that $A$ is a random variable with support in $H$. This modification allows us to define a field with a power-decaying autocovariance function. The MSTOU random field is defined as 
\begin{equation}
	\label{def:mstou}
	\textbf{Z}_t(x):=\int_H\int_{A_t(x)} \exp(-A (t-s)) \, \Lambda(dA,ds,d\xi) \qquad \forall \, (t,x)\in\R\times\R^d,
\end{equation}
where $\Lambda=\{\Lambda(B), B\in \mathcal{B}_b(I)\}$ is a L\'evy basis on $H\times\R\times\R^d$ and $A_t(x)$ is an ambit set. Let $l(A)$ be the density of $\pi$ with respect to Lebesgue measure on $H:=(0,\infty)$ such that
\begin{equation*}
	\int_{0}^{\infty} \frac{1}{A^{d+1}} l(A) \, dA < \infty.
\end{equation*}
In this article it is assumed that $l(A)$ is the Gamma density with shape and rate parameters $\alpha > d+1$ and $\beta > 0$, that is
\begin{equation*}
	l(A)=\frac{\beta^{\alpha}}{\Gamma(\alpha)} A^{\alpha-1} \exp(-\beta A), \qquad \forall A>0.
\end{equation*}
Moreover, the MSTOU can also be proven to be an isotropic random field, see \citep{MSTOU}.

\subsection{Weak dependence for MMAF}
\label{sec:2.2}
MMAFs are random fields that have a specific weak dependence structure. Consider the following sets for all $z\in\R\times\R^d$ and $r\in\R_+$: $V_z:=\{y\in\R\times\R^d : y \leq_{lex}z\}$, $V^r_z:=V_z\cap\{y\in\R\times\R^d:\norm{z-y}_{\infty}\geq r\}$, and $ V_{\Gamma^{\prime}}^{r}:= \bigcap_{l=1}^v V_{t_{j_l}}^r$ for all $\Gamma^{\prime}:=\{t_{j_1},\ldots,t_{j_{v}}\} \subset \R\times\R^d$, where $<_{lex}$ indicates the lexicographic order. Let $\mathcal{G}_u^*$ and $\mathcal{G}_u$, for $u\in\N$, be the classes of of bounded functions from $\R^u$ to $\R$ and Lipschitz continuous functions from $\R^u$ to $\R$, respectively. Then a random field $\textbf{Z}$ is $\theta$-lex-weakly dependent if
\begin{equation*}
	\theta_{lex}(r):=\sup_{u,v\in\N}\theta_{u,v}(r) \underset{r\ra\infty}{\longrightarrow} 0,
\end{equation*} 
where
\begin{equation*}
	\theta_{u,v}(r):=\sup\left\{\frac{|Cov(F(\textbf{Z}_{\Gamma}),G(\textbf{Z}_{\Gamma^{\prime}}))|}{\norm{F}_{\infty}v Lip(G)}, \, F\in\mathcal{G}^*_u,G\in\mathcal{G}_v,\Gamma \subset V_{\Gamma^{\prime}}^{r} ,|\Gamma^{\prime}|=u \right\}.
\end{equation*}
For $r>0$, let $\tilde{\theta}_{lex}(r)$ be an upper bound of the $\theta$-lex coefficients. If $\tilde{\theta}_{lex}(r)=\mathcal{O}(\exp(-\lambda r))$, then $\textbf{Z}$ admits exponentially decaying $\theta$-lex coefficients, and if $\tilde{\theta}_{lex}(r)=\mathcal{O}(r^{-\lambda})$ then $\textbf{Z}$ admits power-decaying $\theta$-lex coefficients.

In \cite{mmafGL}, the authors proposed an upper bound of the $\theta_{lex}$ coefficients involving the autocovariance function. Let now $\textbf{Z}$ be a STOU \eqref{def:stou} or MSTOU \eqref{def:mstou}, with $\Lambda^\prime$ having zero mean and finite second moments. Then $\textbf{Z}$ is $\theta$-lex weak dependent and 
\begin{equation}
	\label{eq:thetabound1d}
	\theta_{lex}(r) \leq 2  \sqrt{2Cov(\textbf{Z}_0(0),\textbf{Z}_0(r\min(2,c)))},
\end{equation}
when $d=1$, or
\begin{equation}
	\label{eq:thetabound2dold}
	\theta_{lex}(r) \leq 2  \sqrt{4Cov(\textbf{Z}_0(0,0),\textbf{Z}_0(r\min(1,c/\sqrt{2}),r\min(1,c/\sqrt{2})))},
\end{equation}
when $d=2$.

The key feature of such results is that they allow inferring the decay rate of the $\theta$-lex coefficients $\lambda$ directly from the spatial autocovariance function, linking the dependence structure to the causal one. For $d=1$, it is possible to find a closed form of the spatial autocovariance function, so the generalised method of moments and a plug-in estimator can be used to estimate the decay rate of the $\theta$-lex coefficients \citep{mmafGL}. When $d=2$, following \citep{MSTOU}, finding the explicit form of the spatial autocovariance function requires integrating the volume of the intersection of two $2$-dimensional spheres. This can be written as the integral of the volume of two circumferences with centres not necessarily lying on the coordinate axes of $\R^2$, which can be expressed using the incomplete beta function, see \citep{L11}, and then integrating it. Obtaining a plug-in estimator from these arguments can be computationally cumbersome, so we introduce a different way to estimate the parameters.

As shown in Sect. \ref{sec:3.1}, the decay rate of the $\theta$-lex coefficients and the shape of the ambit set $c$ are fundamental to designing the input-output sequence used to train the SFFN. We follow an approach based on the  weighted least-squares estimator (WLSE, in short) of the sum of the temporal and spatial variograms of the underlying data-generating process to estimate such parameters. Since the design of the input-output sequence used to train the SFFN also requires the shape of the causal structure, a specific parametrisation of the spatial variogram is needed. Unfortunately, this model is not identifiable in the statistical sense, so a novel methodology that takes into account the sum of the temporal and spatial variograms is proposed. The sum is considered in order to obtain an identifiable theoretical model to use in a weighted least-squares estimator. For $d=1,2$ we have a closed formula for the temporal variogram, and so it is for the spatial variogram for $d=1$, defined starting from \eqref{eq:thetabound1d}. Instead, we select a parametric family that models the spatial variogram when $d=2$ based on a lower and an upper bound of the involved covariance, see supplementary material. A similar approach can be seen in \citep{B15}, where the author studies the asymptotic behaviour of the parameters of the covariance of a misspecified Gaussian process, assuming that the data are Gaussian distributed. We showcase the latter in the case of the STOU and MSTOU processes. Please note that the upper bound can be easily extended to a general MMAF of type \eqref{def:mmaf} for general $d$, but this is outside the scope of this work. 

Let $\textbf{Z}=(\textbf{Z}_t(x))_{(t,x)\in\R\times\R^2}$ be an STOU \eqref{def:stou} or MSTOU \eqref{def:mstou} with $\Lambda^\prime$ having zero mean and finite second moments. Then $\textbf{Z}$ is $\theta$-lex weak dependent and 
\begin{equation}
	\begin{split}
		\label{thetabound2-dimensional}
		\theta_{lex}(r) & \leq 2 \left( \int_H \int_{A_0(0,0) \cap V_{(0,0)}^{\psi}} Var\left(\Lambda^{\prime}\right) \exp(2As) \, d\xi ds\pi(dA) \right)^{\frac{1}{2}}\\
		& \leq 4 \sqrt{ Cov\left(\textbf{Z}_0(0,0),\textbf{Z}_0\left( \hat{\psi}, \hat{\psi} \right)\right)}=:\tilde{\theta}_{lex}(r),
	\end{split}
\end{equation}
where
\begin{equation*}
	\psi(r) :=  \frac{r\min\left(1,1/c\right)}{\sqrt{3(1+c^2)}},\quad\hat{\psi}(r) := \psi(r)\min\left(1,c/\sqrt{2}\right).
\end{equation*}
Note that the first inequality follows from \eqref{eq:thetabound2dold} by considering $\psi$ instead of $r$. Such a slight modification in the bound simplifies the calculations of the bound. 

Therefore, the lower bounds follow directly from Eq. \eqref{thetabound2-dimensional}, see supplementary material for the details, and the upper bounds follow from considerations on the integration domain of the kernel function, see supplementary material, made ad hoc for these two processes.

\section{MMAF variogram-based WLS estimator}
\label{sec:3}
Given a stationary random field $\textbf{Z}=(\textbf{Z}_t{(x)})_{(t,x) \in\R\times\R^d}$, the spatial and temporal variograms are defined, respectively, as follows. $\forall x,\upsilon\in\R^d$ and $\forall\, t,\tau\in\R$,
\begin{equation}
	\label{def:Svar}
	2\gamma_{S}(\upsilon;\xi):=Var(Z_t(x+\upsilon)-Z_t(x))=Var(Z_0(x+\upsilon)-Z_0(x)),
\end{equation}
and 
\begin{equation}
	\label{def:Tvar}
	2\gamma_{T}(\tau;\xi):=Var(Z_{t+\tau}(x)-Z_t(x))=Var(Z_{\tau}(0)-Z_0(0)),
\end{equation}
where $\xi\in\Xi\subset\R^q$ are the parameters on which the temporal and spatial variograms depend, and define
\begin{equation*}
	2\gamma(\tau,\upsilon;\xi):=2\gamma_{T}(\tau;\xi)+2\gamma_{S}(\upsilon;\xi)
\end{equation*}

\begin{Assumption}
	\upshape
	\label{asymptotic:parameters}
	The parameter space $\Xi\subset\R^q$ is compact and large enough such that the true parameter $\xi_0$ lies in its interior. 
\end{Assumption}

The MMAF variogram-based WLS estimator strategy is employed. Let $(T_n)_{n\geq 1}$ be a sequence of sets containing all temporal sample sites, and let $(L_n(t,\upsilon))_{n\geq 1}$ be a sequence of sets containing all spatial sample sites at mutual spatial distance (spatial lag) $\upsilon \in \R^d$ and the same observation time $t\in\R$. Let $(L_n)_{n\geq 1}$ be a sequence of sets containing all spatial sample sites, and let $(T_n(\tau,x))_{n\geq 1}$ be a sequence of sets containing all temporal sample sites at mutual temporal distance, or temporal lag, $\tau \in \R$, with the same observation position $x\in\R$. The estimator is defined as
\begin{equation}
	\label{empvariost}
	\begin{split}
		2\hat{\gamma}_n(\tau,\upsilon) :=& \frac{1}{|L_n|} \sum_{x_j\in L_n} \frac{1}{|T_n(\tau,x_j)|} \sum_{(t_i,x_j) \in T_n(\tau,x_j)} \left(\textbf{Z}_{t_i+\tau}(x_j)-\textbf{Z}_{t_i}(x_j)\right)^2\\
		& + \frac{1}{|T_n|} \sum_{t_i\in T_n} \frac{1}{|L_n(t_i,\upsilon)|} \sum_{(t_i,x_j) \in L_n(t_i,\upsilon)} \left(\textbf{Z}_{t_i}(x_j+\upsilon)-\textbf{Z}_{t_i}(x_j)\right)^2,
	\end{split}
\end{equation}
for all $\tau,\upsilon\in\R\times\R^d$, and it is related to the classical variogram estimator originally defined by Math\'eron in \citep{matheron62}. 
\begin{Remark}
	\upshape
	For $d=1$, the parametrisation is automatically obtained following the definition of the temporal and spatial variograms. 
\end{Remark}

Since we are interested in both the decay rate of the autocovariance function and the shape of the ambit set, a specific parametrisation of the variogram is needed. This parametrisation is not standard and leads to non-identifiable variograms, so we use the temporal and spatial variograms together so that their sum produces an identifiable model. 

Please note that for stationary random fields, \eqref{empvariost} is clearly an unbiased estimator of the sum of the temporal and spatial variograms. However, consistency is not trivial because of the spatio-temporal dependence of the underlying MMAF $\textbf{Z}$ and the form of the lattice, which must satisfy specific conditions. Of course, these issues can be overcome by taking into account the mixing conditions of the underlying MMAF \textbf{Z}, proved in Theorem 3.6 of \citep{PV19}, and by considering specific geometries behind $T_n$, $L_n(t,\upsilon)$, $L_n$ and $T_n(\tau,x)$. All these results are stated in the Theorem below, but first the WLSE associated with \eqref{empvariost} needs to be defined.

Let $\{ \tau_1, \dots, \tau_k\}\subset\R$ and $\{ \upsilon_1, \dots, \upsilon_k\}\subset\R^d$ be finite sets of temporal and spatial lags, respectively, such that the variogram estimator $2\hat{\gamma}_n(\tau_i,\upsilon_i)$ is defined for all $i=1, \dots, k$. Let $V$ be a $k\times k$ positive definite matrix, see \citep{PARDO99}, $g_n(\xi) := (2\hat{\gamma}_n(\tau_1,\upsilon_1) - 2\gamma(\tau_1,\upsilon_1;\xi)$ $, \dots, $ $2\hat{\gamma}_n(\tau_k,\upsilon_k) - 2\gamma(\tau_k,\upsilon_k;\xi))^{\prime}$ be a vector with values in $\R^k$, and $\Gamma(\xi)$ be the $k\times q$ matrix such that $i$-th column corresponds to the derivative of $2\gamma(\tau,\upsilon;\xi)$ with respect to the $i$-th component of $\xi$. The WLSE, corresponding to the weight matrix $V\in\R^{k\times k}$ (assumed positive definite), is defined as
\begin{equation}
	\label{empWLSE}
	\hat{\xi}_n:=\arg\min\{g_n(\xi)^{\prime}Vg_n(\xi): \xi\in\Xi\}.
\end{equation}

We first focus on the a.s. convergence of the estimator \eqref{empWLSE} to the true parameters $\xi_0\in\Xi$, by using Theorem 3.1 of \citep{LS}, and then we analyse conditions under which $\sqrt{a_n}(\hat{\xi}_n-\xi_0)$, with $a_n$ an increasing sequence, converges in distribution to a normal random variable in order to apply Theorem 3.2 of \citep{LS}. The following regularity conditions on the variogram are fundamental to proving these asymptotic results.

\begin{enumerate}[label=(C.\arabic*)]
	\item For any $\epsilon >0$, there exists a $\delta >0$ such that 
	\begin{equation*}
		\inf\left\{ \sum_{i=1}^k (2\gamma(\tau_i,\upsilon_i;\xi_1)-2\gamma(\tau_i,\upsilon_i;\xi_2))^2 : ||\xi_1-\xi_2||\geq \epsilon \right\} > \delta.
	\end{equation*}
	\item
	\begin{enumerate}[label=(\roman*)]
		\item $\sup\{ 2\gamma(\tau,\upsilon;\xi) : (\tau,\upsilon)\in\R^{1+d},\xi\in\Xi \}<\infty$.
		\item[\hspace{2.8em}(ii)] $2\gamma(\tau,\upsilon;\xi)$ has continuous partial derivatives respect to $\xi$ of order $s$. 
	\end{enumerate}
\end{enumerate}
\begin{Remark}
	\upshape
	Please note that $(C.1)$ implies the following condition.
	\begin{enumerate}[label=(C.\arabic*)$^{\prime}$]
		\item
		\begin{equation*}
			\sum_{i=1}^k (2\gamma(\tau_i,\upsilon_i;\xi_1)-2\gamma(\tau_i,\upsilon_i;\xi_2))^2>0,
		\end{equation*}
	\end{enumerate}
	for all $\xi_1\neq\xi_2\in\Xi$. Note that $(C.1)^{\prime}$, plus the continuity of $2\gamma(\tau,\upsilon;\xi)$ on $\Xi$ and the hypothesis that $\Xi$ is a compact set, imply $(C.1)$ and $(C.2)(i)$. Condition $(C.1)^{\prime}$ is easy to check, and it is very clear that it is the global identifiability condition, which is required for any estimator. Indeed, local identifiability is not required here, since the parameters estimated are obtained by minimising the mean squared error between the empirical estimator $2\hat{\gamma}_n(\tau,\upsilon)$ and its theoretical counterpart $2\gamma(\tau,\upsilon;\xi)$ evaluated on $k$ different lags. In particular, this condition guarantees that, for different parameters, the theoretical model differs on a set of $k$ lags, which implies that the global squared-distance criterion can distinguish different parameters.
\end{Remark}

A condition on the lattice $\mathbb{T}\times\mathbb{L}\subset\R\times\R^d$ is needed to apply the pointwise ergodic Theorem of \citep[Theorem 1.2]{LINDESTRAUSS01} and thus use Theorem 3.1 of \cite{LS}. The spatio-temporal lattice $\mathbb{T} \times \mathbb{L}$ is defined by defining $\mathbb{T}$ and $\mathbb{L}$ separately, because of the form of the statistical estimator \eqref{empvariost}. Moreover, a tempered F\o lner sequence (see \citep{LINDESTRAUSS01} for its definition) must be constructed to apply the result from Linderstrauss.

Let $T_0$ be an open subset of $\left( -\frac{1}{2}, \frac{1}{2} \right]$ containing the origin, $\{ \ell_n \}_{n \geq 1}$ be a sequence of positive real numbers such that $\ell_n \rightarrow \infty$ when $n \rightarrow \infty$, define the temporal sampling region $T_n:=\ell_n T_0$, and let $h_t$ be positive real number. The temporal lattice is defined as 
\begin{equation*}
	\mathbb{T}:=\{ h_tz \, : \, z\in\Z \}=h_t\Z,
\end{equation*}
and the temporal sampling sites are the elements of $\mathbb{T}\cap T_n\cap(T_n-\tau)$ for all $n\in\N$, $\tau \in \mathbb{T}$. Note that if $\tau \in \R\setminus \mathbb{T}$ then $t+\tau\notin \mathbb{T}$ for all $t\in\mathbb{T}$. 

Now, let $L_0$ be an open subset of $\left( -\frac{1}{2}, \frac{1}{2} \right]^d$ containing the origin, $\{ l_n \}_{n \geq 1}$ be a sequence of positive real numbers such that $l_n \rightarrow \infty$ when $n \rightarrow \infty$, and define the spatial sampling region $L_n:=l_n L_0$. Let $h^1_s, \dots,h^d_s$ be positive real numbers and let $\mathcal{H}$ be the $d\times d$ diagonal matrix with non-zero elements equal to $h^1_s, \dots,h^d_s$. The spatial lattice is defined as 
\begin{equation*}
	\mathbb{L}:=\{ \mathcal{H}z \, : \, z\in\Z^d \}=\mathcal{H}\Z^d.
\end{equation*}
Thus, the spatial sampling sites are the elements $\mathbb{L}\cap L_n\cap (L_n-\upsilon)$ for all $n \in \N$, $\upsilon \in \mathbb{L}$. Note that if $\upsilon \in \R^d\setminus \mathbb{L}$ then $x+\upsilon\notin \mathbb{L}$ for all $x\in\mathbb{L}$. 

The set containing all the temporal sampling sites for a fixed spatial position $x$ having temporal distance $\tau$ is defined for all $\tau\in\R$ and $x\in\R^d$ as follows
\begin{equation*}
	T_n(\tau,x):=\left\{ (t,x): t,t+\tau \in\mathbb{T}\cap T_n\right\}=(\mathbb{T}\cap T_n)\cap (\mathbb{T}\cap (T_n - \tau)),
\end{equation*}
with the convention that $T_n(\tau,x)=\emptyset$ if $\tau \notin\mathbb{T}$ or $x\notin\mathbb{L}\cap L_n$. Without loss of generality, it is possible to assume $T_n(t,\upsilon)=\sqrt[1+d]{n}$ for all $n\geq 1$, see supplementary material.

\begin{Assumption}
	\label{latticet}
	\upshape
	Consider a fixed $\tau\in\R$. For any sequence $\{ t_n \}_{n \geq 0}\subset\R_+$ such that $t_n \rightarrow 0$ as $n \rightarrow \infty$, it holds that $|\{t\in\R: \mbox{dist}(t,\partial (T_0\cap(T_0 - \tau t_n))\leq t_n\}|=\mathcal{O}(t_n)$.
\end{Assumption}

The set containing all the spatial sampling sites for a fixed time $t$ having spatial distance $\upsilon$ is defined for all $t\in\R$ and $\upsilon\in\R^d$ as follows
\begin{equation*}
	L_n(t,\upsilon):=\left\{ (t,x): x,x+\upsilon \in\mathbb{L}\cap L_n\right\}=(\mathbb{L}\cap L_n)\cap (\mathbb{L}\cap (L_n - \upsilon)),
\end{equation*}
with the convention that $L_n(t,\upsilon)=\emptyset$ if $t\notin\mathbb{T}\cap T_n$ or $\upsilon \notin\mathbb{L}$. Without loss of generality, it is possible to assume $L_n(t,\upsilon)=\sqrt[1+d]{n^d}$ for all $n\geq 1$, see supplementary material.

\begin{Assumption}
	\label{lattices}
	\upshape
	Consider a fixed $\upsilon\in\R^d$. For any sequence $\{ t_n \}_{n \geq 0}\subset\R_+$ such that $t_n \rightarrow 0$ as $n \rightarrow \infty$, it holds that $|\{x\in\R^d: \mbox{dist}(x,\partial (L_0\cap(L_0 - \upsilon t_n))\leq t_n\}|=\mathcal{O}(t_n)$.
\end{Assumption}
Please note that even if the assumption is done on $\partial (L_0 \cap (L_0 - \upsilon t_n)))$ it holds also on $\partial \mathcal{H}^{-1}(L_0 \cap (L_0 - \upsilon t_n)))$ because $\mathcal{H}$ is a (strictly) positive-definite matrix. 

We need to introduce two notations before stating the CLT for the statistical estimator \eqref{empvariost}. Let $\textbf{Y} = (\textbf{Y}_t(x))_{(t,x) \in\R\times\R^d}$ and $\textbf{X} = (\textbf{X}_t(x))_{(t,x) \in\R\times\R^d}$ be the process defined as
\begin{equation}
	\label{def:Y}
	\textbf{Y}_t(x):=
	\begin{pmatrix}
		\textbf{Z}_t(x)\\
		\textbf{Z}_{t+\tau_1}(x) \\
		\dots\\
		\textbf{Z}_{t+\tau_k}(x) \\
		\textbf{Z}_t(x+\upsilon_1)\\
		\dots\\
		\textbf{Z}_t(x+\upsilon_k)
	\end{pmatrix},
	\qquad \forall \, (t,x)\in\R\times\R^d,
\end{equation}
and
\begin{equation}
	\label{def:X}
	\textbf{X}_t(x):=
	\begin{pmatrix}
		(\textbf{Z}_{t+\tau_1}(x) - \textbf{Z}_t(x))^2 + (\textbf{Z}_t(x+\upsilon_1)- \textbf{Z}_t(x))^2\\
		\dots\\
		(\textbf{Z}_{t+\tau_k}(x) - \textbf{Z}_t(x))^2 + (\textbf{Z}_t(x+\upsilon_k)- \textbf{Z}_t(x))^2
	\end{pmatrix},
	\qquad \forall \, (t,x)\in\R\times\R^d,  
\end{equation}
where $\{ \tau_1, \dots, \tau_k\}\subset\R$, $\{ \upsilon_1\dots, \upsilon_k\}\subset\R^d$.
\begin{Proposition}
	\label{inheritancee:X}
	\upshape
	Let $\textbf{X}$ be the random field \eqref{def:X}, and let $\textbf{Z}$ be an MMAF \eqref{def:mmaf} with $\Lambda^\prime$ having zero mean and  finite moments of order $4+2\eta$, for some $\eta>0$. If $\textbf{Z}$ is $\theta$-lex weakly dependent, then 
	\begin{equation*}
		\mathbb{E}\left[ \norm{\textbf{X}_t(x)-\mathbb{E}[\textbf{X}_t(x)]}^{2+\eta} \right]<\infty,
	\end{equation*}
	and $\textbf{X}$ is $\theta$-lex weakly dependent with coefficients satisfying 
	\begin{equation*}
		\theta_{\textbf{X}} (r) \leq\mathcal{C} \theta_{\textbf{Y}}(r)^{\frac{\eta}{1+\eta}} \leq \mathcal{C}\sqrt{2k+1}\, \hat{\theta}_{\textbf{Z}}\left(r - \psi^{-1} \left(M \right) \right)^{\frac{\eta}{1+\eta}} \qquad \mbox{ for } \;r\geq M,    
	\end{equation*}
	where 
	\begin{equation*}
		\begin{split}
			\hat{\theta}_{\textbf{Z}}&:=Var(\Lambda^{\prime}) \int_H\int_{A_0(0)\cap V_0^{\psi-M}} f(A,t-s,x-\xi)^2\,d\xi ds \pi(dA)\\
			M&:=\max_{1\leq i \leq k}\{|\tau_i|,\norm{\upsilon_i}_{\infty}\},\\
			\psi & :=  \frac{r\min\left(1,1/c\right)}{\sqrt{3(1+c^2)}},
		\end{split}
	\end{equation*}
	and $\mathcal{C}$ is a positive constant independent of $r$.
\end{Proposition}

\begin{Theorem}
	\label{consitency}
	\upshape
	Let $\textbf{Z}$ be an MMAF \eqref{def:mmaf} with square integrable kernel function and $\Lambda^\prime$ having zero mean and finite second moments, and let $\xi_0\in\Xi$ be the true parameter vector. Under Assumption \ref{asymptotic:parameters}, if  Assumptions \ref{latticet} and \ref{lattices} hold, respectively, for all $\tau_1,...,\tau_k$ and $\upsilon_1,...,\upsilon_k$ in \eqref{empWLSE}, and if conditions $(C.1)$ and $(C.2)$ hold with $s=0$, then 
	\begin{equation*}
		\hat{\xi}_n \overset{a.s}{\longrightarrow} \xi_0, n\longrightarrow\infty.
	\end{equation*}
\end{Theorem}

\begin{Theorem}
	\label{CLT}
	\upshape
	Let $\textbf{Z}$ be an MMAF \eqref{def:mmaf} with $f\in L^{4+2\eta}(I)$ and $\Lambda^\prime$ having zero mean and finite moments of order $4+2\eta$, for some $\eta>0$. Suppose that $\theta_{\textbf{X}}(r)\in\mathcal{O}(r^{-u})$, with $u>(1+d)(1+\frac{1}{\eta})$, where $\textbf{X}$ is the MMAF defined in \eqref{def:X}. Let $\xi_0\in\Xi$ be the true parameter. Let $(D_n)_{n\geq 1}$ be a sequence of finite subsets of $\Z^{1+d}$ such that
	\begin{equation*}
		\lim_{n\rightarrow\infty} |D_n|=\infty \quad \mbox{ and } \quad \lim_{n\rightarrow\infty} \frac{|\partial D_n|}{|D_n|}=0.
	\end{equation*}
	Under Assumptions \ref{asymptotic:parameters}, if conditions $(C.1)$ and $(C.2)$ hold with $s=1$ and if rank$(\Gamma(\xi_0))=q$, then 
	\begin{equation}
		\label{asymptotitc}
		a_n^{1/2}(\hat{\xi}_n-\xi_0) \overset{d}{\longrightarrow} N(0,\Sigma_V(\xi_0)), \; n \longrightarrow \infty,
	\end{equation}
	where
	\begin{equation*}
		\begin{split}
			&a_n:=|D_n|,\\
			&\Sigma_V(\xi):= B(\xi) \Gamma(\xi)^{\prime} V \Sigma V(\xi) \Gamma(\xi) B(\xi),\\
			&\Sigma:=\sum_{(t,x)\in\Z^{1+d}}\mathbb{E}[ (\textbf{X}_0(0) - \mathbb{E}[\textbf{X}_0(0)])^{\prime} (\textbf{X}_{t}(x) - \mathbb{E}[\textbf{X}_{t}(x)]) ],\\
			&B(\xi):=(\Gamma(\xi)^{\prime}V\,\Gamma(\xi))^{-1}.
		\end{split}
	\end{equation*}
\end{Theorem}

\subsection{2-dimensional STOU and MSTOU}
\label{sec:3.1}
In this section, the $d=1$ case for the STOU \eqref{def:stou} and MSTOU \eqref{def:mstou} is presented as a different approach from the classical plug-in estimator, used in \citep{mmafGL}, and to show that the proposed WLSE also works for a lower-dimensional case. It is possible to find the temporal and spatial variograms of both these models by using, respectively, definitions \eqref{def:Tvar} and \eqref{def:Svar}. For the STOU, they have the following expression $\forall\,(\tau,\upsilon)\in\R^2$
\begin{equation}
	\label{STOU1dvar}
	\begin{split}
		2\gamma_{T}(\tau;\xi)=&Var(\Lambda^{\prime})\frac{c}{A^2} \left( 1- \exp\left\{ -A|\tau| \right\}\right),\\
		2\gamma_{S}(\upsilon;\xi)=&Var(\Lambda^{\prime})\frac{c}{A^2} \left( 1- \exp\left\{ -\frac{A}{c}|\upsilon| \right\}\right),
	\end{split}
\end{equation}
where the parameter vector is $\xi=(A,c,Var(\Lambda^{\prime}))\in\Xi\subset\R^3_+$. The MSTOU spatial variogram is, $\forall \, (\tau,\upsilon)\in\R^2$
\begin{equation}
	\label{MSTOU1dvar}
	\begin{split}
		2\gamma_{T}(\tau;\xi)&= \frac{Var(\Lambda^{\prime}) c \beta^2}{(\alpha-1)(\alpha-2)} \left(1- \left(1 + \frac{|\tau|}{\beta}  \right)^{-(\alpha-2)}\right),\\
		2\gamma_{S}(\upsilon;\xi)&= \frac{Var(\Lambda^{\prime}) c \beta^2}{(\alpha-1)(\alpha-2)} \left(1- \left(1 + \frac{|\upsilon|}{\beta c}  \right)^{-(\alpha-2)}\right),
	\end{split}
\end{equation}
where the parameter vector is $\xi=(\alpha,\beta,c,Var(\Lambda^{\prime}))\in\Xi\subset(2,\infty)\times\R^3_+$.

\begin{Corollary}
	\label{CLT1d}
	\upshape
	Let $\textbf{Z}=(\textbf{Z}_t(x))_{(t,x)\in\R\times\R}$ be a zero-mean STOU \eqref{def:stou} or MSTOU \eqref{def:mstou} having finite moments of order $4+2\eta$, for some $\eta>0$, and let $\xi_0\in\Xi$ be the true parameter vector. Suppose that, in the case of the MSTOU, $\alpha-2>4(1+\frac{1}{\eta})^2$. Under Assumptions \ref{asymptotic:parameters}, if Assumptions \ref{latticet} and \ref{lattices} hold, respectively, for all $\tau_1,...,\tau_k$ and $\upsilon_1,...,\upsilon_k$ in \eqref{empWLSE}, if $k\geq 3$ in the case of STOU, or if $k\geq 4$ in the case of MSTOU, then
	\begin{equation*}
		\begin{split}
			&\hat{\xi}_n \overset{a.s}{\longrightarrow} \xi_0, n\longrightarrow\infty,\\
			&a_n^{1/2}(\hat{\xi}_n-\xi_0) \overset{d}{\longrightarrow} N(0,\Sigma_V(\xi_0)), \; n \longrightarrow \infty,
		\end{split}
	\end{equation*}
	where
	\begin{equation*}
		\begin{split}
			&a_n=n,\\
			&\Sigma_V(\xi):= B(\xi) \Gamma(\xi)^{\prime} V \Sigma V(\xi) \Gamma(\xi) B(\xi),\\
			&\Sigma:=\sum_{(t,x)\in\mathbb{T\times\mathbb{L}}}\mathbb{E}[ (\textbf{X}_0(0) - \mathbb{E}[\textbf{X}_0(0)])^{\prime} (\textbf{X}_{t}(x) - \mathbb{E}[\textbf{X}_{t}(x)]) ],\\
			&B(\xi):=(\Gamma(\xi)^{\prime}V\,\Gamma(\xi))^{-1}.
		\end{split}
	\end{equation*}
\end{Corollary}

\subsection{3-dimensional STOU and MSTOU}
\label{sec:3.2}
This section presents the $d=2$ case for the STOU \eqref{def:stou} and MSTOU \eqref{def:mstou}. Two parametric families for the corresponding spatial variograms are chosen by taking into account the lower bound of the spatial autocovariance function given by \eqref{thetabound2-dimensional} and an upper bound obtained by ad hoc calculations (a detailed explanation is provided in the supplementary material). Please note that the variance can be obtained for these models, so this information can also be used. Let's focus on the STOU and consider the following function
\begin{equation}
	\label{STOU3dcovariance}
	C(\upsilon;\xi^*) = Var(\Lambda^{\prime}) \frac{\pi c^2}{4A^3} \exp\left(- \frac{2A}{c} \norm{\upsilon} \right) \left( 1-\frac{\norm{\upsilon}}{\kappa_1} \right)^2_+, \; \forall\,\upsilon\in\R^2,
\end{equation}
where the parameter vector is $\xi^* = (A, c, Var(\Lambda^{\prime}), \kappa_1) \in \Xi^* \subset \R^3_+\times\R$. This is a well-known covariogram model. Please note that $\left( 1-\norm{\upsilon} /\kappa_1 \right)^2_+$ is a positive definite function; indeed, it represents the Askey covariogram model \citep{Askey73, Gneiting99}.

The temporal variogram of the STOU can be calculated as done for the $d=1$ case, while a parametric family for the spatial variogram of the STOU \eqref{def:stou} is considered following \eqref{STOU3dcovariance}. For all $(\tau,\upsilon)\in\R^3$ 
\begin{equation}
	\label{STOU2-dimensionalreprvar}
	\begin{split}
		2\gamma_T(\tau;\xi^*) &= Var(\Lambda^{\prime}) \frac{\pi c^2}{2A^3} \left(1-\exp\left(-A |\tau| \right)\right),\\
		2\gamma^*_S(\upsilon;\xi^*) &= Var(\Lambda^{\prime}) \frac{\pi c^2}{2A^3} \left(1-\exp\left(-\frac{A}{c}\norm{\upsilon}\right)\left( 1-\frac{\norm{\upsilon}
		}{\kappa_1} \right)^2_+\right),
	\end{split}
\end{equation}
where the parameter vector is $\xi^* = (A, c, Var(\Lambda^{\prime}), \kappa_1) \in \Xi^* \subset \R^4_+$ compact set.

Regarding the MSTOU, consider the following function
\begin{equation}
	\label{MSTOU3dcovariance}
	C(\upsilon;\xi^*) = \frac{Var(\Lambda^{\prime})\pi c^2\beta^{3}}{4(\alpha-1)(\alpha-2)(\alpha-3)} \left( 1+\frac{\norm{\upsilon}
	}{\beta c} \right)^{3-\alpha} \left( 1-\frac{\norm{\upsilon}
	}{\kappa_1} \right)^2_+\left( 1+\frac{\norm{\upsilon}
	}{\kappa_2} \right)^{-2},
\end{equation}
where the parameter vector is $\xi^*=(\alpha,\beta,c,Var(\Lambda^{\prime}),\kappa_1,\kappa_2) \in \Xi^* \subset (3,\infty) \times \R^5_+$. This is a well-known covariogram model, since it involves the product of the so-called Cauchy family, which is a valid covariogram model as shown in \citep{MW97} and in \citep{G00}, and the Askey covariogram model used in the case of the STOU as well. 

The temporal variogram of the MSTOU can be calculated as done for the $d=1$ case, while a parametric family for the spatial variogram of the MSTOU \eqref{def:mstou} is considered, this time following \eqref{MSTOU3dcovariance}. For all $(\tau,\upsilon)\in\R^3$
\begin{equation}
	\label{MSTOU2-dimensionalreprvar}
	\begin{split}
		2\gamma_T(\tau;\xi^*) &= \frac{Var(\Lambda^{\prime})\pi c^2\beta^{3}}{2(\alpha-1)(\alpha-2)(\alpha-3)} \left(1-\left( 1+\frac{|\tau| }{\beta} \right)^{-(\alpha-3)} \right),\\
		2\gamma_S^*(\upsilon;\xi^*) &= \frac{Var(\Lambda^{\prime})\pi c^2\beta^{3}}{2(\alpha-1)(\alpha-2)(\alpha-3)} \left(1-\left( 1+\frac{\norm{\upsilon} }{\beta c} \right)^{-(\alpha-3)}\times\right.\\ 
		&\left.\left( 1-\frac{\norm{\upsilon} }{\kappa_1} \right)^2_+\left( 1+\frac{\norm{\upsilon} }{\kappa_2} \right)^{-2}\right),
	\end{split}
\end{equation}
where the parameter vector is $\xi^*=(\alpha, \beta, c, Var(\Lambda^{\prime}), \kappa_1, \kappa_2) \in \Xi^* \subset (3,\infty) \times \R^5_+$. 

Let $g^*_n(\xi^*) = (2\hat{\gamma}_n(\tau_1,\upsilon_1)-2\gamma^*(\tau_1,\upsilon_1;\xi^*), \dots, 2\hat{\gamma}_n(\tau_k,\upsilon_k)-2\gamma^*(\tau_k,\upsilon_k;\xi^*))^{\prime}$ be a vector with values in $\R^k$, where $2\gamma^*(\tau,\upsilon;\xi^*)=2\gamma_T(\tau;\xi^*)+2\gamma^*(\upsilon;\xi^*)$, and let $\Gamma^*(\xi^*)$ be the matrix with columns equal to the derivatives of the parametrised family of $2\gamma^*(\tau,\upsilon;\xi^*)$ with respect to the parameters $\xi^*$ calculated on the $k$ lags $\{(\tau_1,\upsilon_1),$ $\dots,$ $(\tau_k,\upsilon_k)\}\subset\R^{1+d}$. Define $D\Gamma^*(\xi^*)$ as a $k\times q\times q$ tensor which represents the Hessian of $2\gamma^*(\tau,\upsilon;\xi^*)$, with respect $\xi^*$, evaluated at the $k$ spatio-temporal lags, and let $G:\R^q \rightarrow \R^q$ be the linear functional defined as
\begin{equation*}
	G(\xi^*)=(\Gamma^*(\xi^*)^\prime V \Gamma^*(\xi^*)) \xi^* - (D\Gamma^*(\xi^*)\,\xi^*)^\prime V b(\xi_0,\xi^*),
\end{equation*}
where $b(\xi,\xi^*)=(2\gamma(\tau_1,\upsilon_1;\xi)-2\gamma^*(\tau_1,\upsilon_1;\xi^*), \dots, 2\gamma(\tau_k,\upsilon_k;\xi)-2\gamma^*(\tau_k,\upsilon_k;\xi^*))^{\prime}$. The WLSE, corresponding to the weight matrix $V\in\R^{k\times k}$, is defined as 
\begin{equation}
	\label{empWLSErepr1}
	\hat{\xi}_n^*=\arg\min\{g_n^*(\xi^*)^{\prime} V g_n^*(\xi^*): \xi^* \in\Xi^* \}, \qquad \forall n\in\N.
\end{equation}

\begin{Theorem}
	\label{consistency3d}
	\upshape
	Let $\textbf{Z}$ be an MMAF \eqref{def:mmaf} with square integrable kernel function and $\Lambda^\prime$ having zero mean and  finite  second moments, and let $\xi_0\in\Xi$ be the true parameter of $2\gamma(\tau,\upsilon;\xi)$. Under Assumption \ref{asymptotic:parameters} (made for $\xi^*_0$, defined below), if  Assumptions \ref{latticet} and \ref{lattices} hold, respectively, for all $\tau_1,...,\tau_k$ and $\upsilon_1,...,\upsilon_k$ in \eqref{empWLSE}, and if conditions $(C.1)$ and $(C.2)$ hold for $2\gamma^*(\tau,\upsilon;\xi^*)$ with $s=0$, then 
	\begin{equation*}
		\hat{\xi}^*_n \overset{a.s}{\longrightarrow} \xi_0^*:=\arg\min_{\Xi^*} \left\{ b(\xi_0,\xi^*)^{\prime} V b(\xi_0,\xi^*) \right\}, n\longrightarrow\infty.
	\end{equation*} 
\end{Theorem}

Theorem \ref{consistency3d} states that $\xi^*_0$ is the best approximation of $\xi_0$ within the parametric family $2\gamma^*(\tau,\upsilon;\xi^*)$ chosen. Note that the theorem holds under the misspecification of the parametric family.

\begin{Theorem}
	\label{asymptotic3d}
	\upshape
	Let $\textbf{Z}$ be an MMAF \eqref{def:mmaf} with $f\in L^{4+2\eta}(I)$ and $\Lambda^\prime$ having zero mean and  finite moments of order $4+2\eta$, for some $\eta>0$. Suppose that $\theta_{\textbf{X}}(r)\in\mathcal{O}(r^{-u})$, with $u>(1+d)(1+\frac{1}{\eta})$, where $\textbf{X}$ is the MMAF defined in \eqref{def:X}. Let $\xi_0$ be the true parameters of $2\gamma(\tau,\upsilon;\xi)$, and let $\xi_0^*$ as defined in Theorem \ref{consistency3d}. Let $(D_n)_{n\geq 1}$ be a sequence of finite subsets of $\Z^{1+d}$ such that
	\begin{equation*}
		\lim_{n\rightarrow\infty} |D_n|=\infty \quad \mbox{ and } \quad \lim_{n\rightarrow\infty} \frac{|\partial D_n|}{|D_n|}=0.
	\end{equation*}
	Under Assumptions \ref{asymptotic:parameters} (made for $\xi^*_0$), if conditions $(C.1)$ and $(C.2)$ hold with $s=2$, if rank$(\Gamma^*(\xi^*_0))=q$ and $G$ is invertible at $\xi^*_0$, then 
	\begin{equation}
		a_n^{1/2}(\hat{\xi}^*_n-\xi^*_0) \overset{d}{\longrightarrow} N(0,\Sigma_V(\xi^*_0)), \; n \longrightarrow \infty,
	\end{equation}
	where 
	\begin{equation*}
		\begin{split}
			&a_n:=|D_n|,\\
			&\Sigma_V(\xi):= G(\xi^*)^{-1} \Gamma^*(\xi)^{\prime} V \Sigma V(\xi) \Gamma^*(\xi) G(\xi^*)^{-1},\\
			&\Sigma:=\sum_{(t,x)\in\mathbb{T\times\mathbb{L}}}\mathbb{E}[ (\textbf{X}_0(0) - \mathbb{E}[\textbf{X}_0(0)])^{\prime} (\textbf{X}_{t}(x) - \mathbb{E}[\textbf{X}_{t}(x)]) ].
		\end{split}
	\end{equation*}
\end{Theorem}

Regarding Theorem \ref{asymptotic3d}, note that the error introduced because of the misspecification of the parametric family $2\gamma^*(\tau,\upsilon;\xi^*)$ is taken into account in the variance and not in the mean of the asymptotic normal distribution, because of the first-order condition. Moreover, if the real variogram is within the parametric family $2\gamma^*(\tau,\upsilon;\xi^*)$, then the linear operator $H$ corresponds to the usual matrix $\Gamma^*(\xi^*)^\prime V \Gamma^*(\xi^*)$.

\begin{Corollary}
	\label{CLT2dtrue}
	\upshape
	Let $\textbf{Z}=(\textbf{Z}_t(x))_{(t,x)\in\R\times\R^2}$ be the STOU \eqref{def:stou}, or the MSTOU \eqref{def:mstou} with $\Lambda^\prime$ having zero mean and finite moments of order $4+2\eta$, for some $\eta>0$, and suppose that, in the case of the MSTOU, $\alpha-3>6(1+\frac{1}{\eta})^2$. Let $\xi_0$ be the true parameters of $2\gamma(\tau,\upsilon;\xi)$, and let $\xi_0^*$ as defined in Theorem \ref{consistency3d}.
	
	Suppose that Assumption \ref{asymptotic:parameters} (made for $\xi^*_0$) holds, and suppose that Assumptions \ref{latticet} and \ref{lattices} hold, respectively, for all $\tau_1,...,\tau_k$ and $\upsilon_1,...,\upsilon_k$ in \eqref{empWLSE}, hold. If $\kappa_{1,min}>\max\left\{\norm{\upsilon_i} : 1\leq i\leq k \right\}$, where $[\kappa_{1,min},\kappa_{1,max}]$ is the assumed compact set in which $\kappa_1$ lies, if $G$ is invertible at $\xi^*_0$, and if $k\geq4$, in the case of STOU, or if $k\geq 5$, in the case of MSTOU, then
	\begin{equation*}
		\begin{split}
			&\hat{\xi}^*_n \overset{a.s}{\longrightarrow} \xi_0^*=\arg\min_{\Xi^*} \left\{ b(\xi_0,\xi^*)^{\prime} V b(\xi_0,\xi^*) \right\}, n\longrightarrow\infty,\\
			&a_n^{1/2}(\hat{\xi}^*_n-\xi^*_0) \overset{d}{\longrightarrow} N(0,\Sigma_V(\xi^*_0)), \; n \longrightarrow \infty,
		\end{split}
	\end{equation*}
	where
	\begin{equation*}
		\begin{split}
			&a_n=n,\\
			&\Sigma_V(\xi^*):= G(\xi^*)^{-1} \Gamma^*(\xi^*)^{\prime} V \Sigma V(\xi^*) \Gamma^*(\xi^*) G(\xi^*)^{-1},\\
			&\Sigma:=\sum_{(t,x)\in\mathbb{T\times\mathbb{L}}}\mathbb{E}[ (\textbf{X}_0(0) - \mathbb{E}[\textbf{X}_0(0)])^{\prime} (\textbf{X}_{t}(x) - \mathbb{E}[\textbf{X}_{t}(x)]) ].
		\end{split}
	\end{equation*}
\end{Corollary}

\begin{Remark}
	\upshape
	Note that in the case that the parametrised family of spatial variograms contain the true spatial variogram, then the linear operator $G$ reduces to $\Gamma^*(\xi^*)^\prime V \Gamma^*(\xi^*)$, and so the assumption on the rank of $\Gamma^*(\xi^*)$ is enough to ensure the invertibility of $G$. In general, the invertibility of $G$ can only be proven empirically, since the term $b(\xi_0,\xi^*)$ is generally unknown. 
\end{Remark}

\section{Feature extraction}
\label{sec:4}
MMAF-guided learning addresses probabilistic forecasting by employing a SFFN with parameters drawn from a generalised posterior distribution \citep{OptCentric} obtained by minimising a PAC Bayesian bound over a sequence of input-output pairs. The latter are extracted from the raster dataset following a spatio-temporal embedding that encodes the causal structure and spatio-temporal dependencies of the data-generating process. The embedding is a specific set of spatio-temporal locations used to extract the input-output sequence from the observed raster dataset to build the training, validation, and test sets; the number of elements employed represents the features that can be learnt once the embedding is defined. The design of the spatio-temporal embedding is derived from the shape of the ambit set and the dependence structure given by the underlying data-generating process. Indeed, the number of spatio-temporal locations is determined by $c$ and by the decay rate of the autocovariance function.

\subsection{Embedding}
\label{sec:4.1}
On a technical level, the raster dataset is pre-processed to be treated as a set composed of input-output pairs from the observed raster dataset selected by following a specific embedding of the index set $\mathbb{T}_0 \times \mathbb{L}_0$. For a given spatio-temporal position $(t,x^*)\in\mathbb{T}_0 \times \mathbb{L}_0$, the related features are defined by means of the index set
\begin{equation*}
	\begin{split}
		I(t,x^*):=\{ (i_s,x_s)\in\mathbb{T} \times \mathbb{L}: \|x^*-x_s \| \leq c \, (t-i_s) \, & \textrm{ for } \, 0< t-i_s\leq p,\\
		& \textrm{and } \, (i_s,x_s)<_{lex} (i_{s+1},x_{s+1}) \},
	\end{split}
\end{equation*} 
for $t=t_0+i a$ with $i \in\left\{1,\dots,\left \lfloor \frac{N}{a} \right \rfloor\right\}$,  $c>0$, having cardinality $D:=|I(t,x^*)|$, where the symbol $<_{lex}$ indicates that the point $(i_s,x_s)$ is less than $(i_{s+1},x_{s+1})$ in lexicographic order.

Each input vector $X_i$ corresponds to a sample from $l(t_0+ia,x^*)$ defined in (\ref{lightcone2}). The parameters $a>0$ and $p>0$ satisfy $a,p \in \N$ and $a \geq p+1$. Such a set corresponds to a discretisation in space and time of the ambit set $A_t(x)$ defined in (\ref{ass_light}). The total number of input-output pairs employed represents the features that can be automatically learnt once the embedding is defined and the features are extracted. For all $i=1,\ldots,\lfloor \frac{N}{a} \rfloor$, the sequence of input-output $(X_i,Y_i)$ is defined as follows.
\begin{equation}
	\label{st_emb}
	X_i:=(Z_{i_1}(x_{1}), \dots, Z_{i_{D}}(x_{D}))^{\top} \, \textrm{ and } \, Y_i:=Z_{t_0+ia}(x^*),
\end{equation}
where $(i_s,x_s) \in I(t_0+ia,x^*)$ and $(i_s,x_s)<_{lex} (i_{s+1},x_{s+1})$ for all $s=1,\ldots, D-1$.  

\begin{figure}[!htbp]
	\centering
	
	\includegraphics[width=4.5cm, height=3cm]{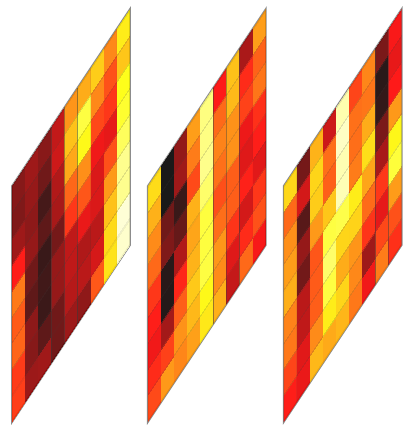}
	\hspace{0.2cm}
	\raisebox{1.5cm}{\Large$\longrightarrow$}  
	\hspace{0.2cm}
	\includegraphics[width=4.5cm, height=3cm]{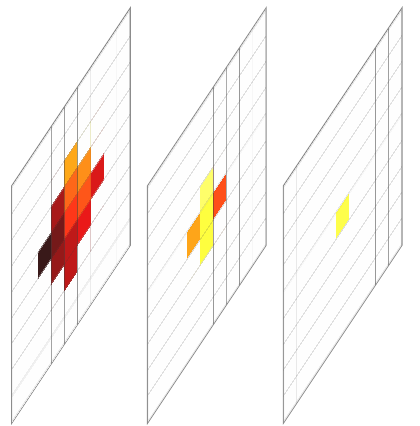}	
	
	\caption{The figure illustrates how a single feature $(X_i, Y_i)$ is extracted from the 3-dimensional raster dataset following the embedding for $c=1$ and $p=2$.}
	\label{fig:1}
\end{figure}

Figure \ref{fig:1} shows an example for $d=2$ in which the input-output pairs are represented; in this instance, the input vector corresponds to $34$ spatial locations. The forecasting task is transformed into a supervised learning instance and addressed by generating an ensemble forecast through a SFFN.
\begin{equation}
	\label{eq:data}
	S_{\left\lfloor \frac{N}{a} \right\rfloor}=\{(X_i,Y_i)\}_{i=1}^{\left\lfloor \frac{N}{a} \right\rfloor}
\end{equation}
indicates the resulting dataset, of size ${\left\lfloor \frac{N}{a} \right\rfloor}$, for a given spatial position $x^*\in\mathbb{L}$.

$\textbf{S}=(\textbf{X}_i,\textbf{Y}_i)_{i \in \Z}$ is the stochastic process generating the data described above. It is defined on the canonical probability space $(\Omega, \mathcal{F}, \mathbb{P})$ and it is stationary because of the property of the data-generating process: each $(\textbf{X}_i,\textbf{Y}_i)$ has values in $\R^D \times \R$ and is identically distributed. $\textbf{S}$ inherits the dependence structure of the field $\textbf{Z}$, as proven in \citep{mmafGL}.

\subsection{PAC-Bayesian bound}
\label{sec:4.2}

MMAF-guided learning is a theory-guided methodology in that a PAC-Bayesian bound, originally presented in \citep{mmafGL}, allows addressing a probabilistic forecasting task by employing a SFFN trained on a specific input-output sequence designed on an embedding obtained from the decay rate of the $\theta$-lex coefficients. 

Let $L^{\epsilon}:=L\wedge\epsilon:\R\times\R \rightarrow [0,\epsilon], (x,y) \mapsto |x-y| \wedge \epsilon$ be the truncated absolute loss function at the accuracy level $\epsilon>0$, and let $\mathcal{H} := \{ h_{\theta}(\cdot): \theta \sim \mathcal{N}(\mu, diag(\kappa))$, for $\mu \in \R^{d_N}$ and $\kappa \in \R^{d_N}_+\}$ be the class of stochastic feed-forward neural networks following the formulation in \cite[Section 3.1]{BCP26}, which is reported again here for better clarity.

\label{remark:sffn}
Let $0$ and $\ell +1$ be the indexes denoting the input and output layers, $l$ the total number of hidden layers (indexed from $1$ to $\ell$), $D$ the dimension of the input space, and
\begin{equation*}
	n_0=D,n_1,\ldots,n_\ell,n_{\ell+1}=1
\end{equation*}
the widths of each layer in the network. For an input  $X_i \in \R^D $,
\begin{equation}
	\label{feed}
	h_{\theta}(X_i)= W^{(\ell+1)}\sigma^{(\ell)}(W^{(\ell)}( \ldots \sigma^{(1)}(W^{(1)}X_i+b^{(1)})+b^{(2)} \ldots)+b^{(\ell)}), 
\end{equation}
where the functions $\sigma^{(1)},\ldots, \sigma^{(l)}$ are ReLu activation functions and $$\theta:=(W^{(1)},\ldots, W^{(\ell)}, W^{(\ell+1)}, b^{(1)},\ldots,b^{(\ell)})$$ corresponds to all the weights and bias parameters of the network. In general it is assumed that $\theta \in \R^{d_N}$.

Given the dataset $S_{\left\lfloor \frac{N}{a}\right\rfloor}$ from \eqref{eq:data}, the resulting training, validation and test sets are extracted as follows: $S_m$, with $1\leq m< \lfloor \frac{N}{a} \rfloor -1$ is the training dataset; similarly, the validation set is defined as $S_{m+1}:=(X_{m+1}, Y_{m+1})$ and the test set is composed by the input-output couple $(X_i, Y_i)\in l(t_0+ia,x^*)$ for $i=m+2,\dots,\lfloor \frac{N}{a} \rfloor$. 
Consequently, the population risk and the empirical risk are defined for each $m \geq 1$ respectively as 
\begin{equation*}
	\begin{split}
		& R(h_{\theta}) := \E[L^{\epsilon}(h_{\theta}(\textbf{X}),\textbf{Y})],\\
		& r(h_{\theta}):=\frac{1}{m}\sum_{i=1}^m L^{\epsilon}(h_{\theta}(X_i), Y_i),
	\end{split}
\end{equation*}

A reference distribution $\pi$ on the space $(\R^D, \mathcal{B}(\R^D))$, where $\mathcal{B}(\R^D)$ indicates the Borel $\sigma$-algebra on $\R^D$, is chosen. This distribution provides an a priori structure on the parameter space $\R^D$, which is interpreted as the belief that certain parameters are more likely than others to yield better performance. Consequently, a distribution over the parameter space $(\R^D, \mathcal{B}(\R^D))$, the so-called generalised posterior distribution $\hat{\rho}$, is learnt during the training routine by addressing an optimisation problem, which consists in minimising the following PAC-Bayesian bound, as shown in \citep{BCP26}. Please note that since the features are extracted from the raster dataset following the embedding, which is designed for every spatial position $x^*\in\mathbb{L}$, the training is run independently for every $x^*\in\mathbb{L}$. Considering all the generalised posterior distributions $\hat{\rho}$, which depend on the data, which are absolutely continuous with respect to the reference distribution $\pi$, for $\delta\in (0,1)$ the following holds
\begin{equation}
	\label{PAC}
	\begin{split}
		\mathbb{P}\Bigg(\forall &\hat{\rho},m\geq 1 :|\hat{\rho}[R(h_{\theta})] -\hat{\rho}[r(h_{\theta})]| \leq  \frac{1}{\sqrt{m}} \left(KL(\hat{\rho},\pi)+\log \left(\frac{1}{\delta}\right)\right) +\frac{\epsilon^2}{2\sqrt{m}} \\
		&+ \left( \frac{\epsilon}{\delta} \pi[2(Lip(h_{\theta})D+1)\theta_{lex}(a-p)] (\chi^2(\hat{\rho},\pi)+1) \right)\Bigg)^{\frac{1}{2}}\geq 1-3\delta,
	\end{split}
\end{equation}
where $\theta_{lex}(a-p)$ are the $\theta$-lex coefficients of the underlying MMAF $\textbf{Z}$ and $Lip(h_{\theta})$ refers to the Lipschitz coefficient of the SFFN $h_{\theta}$ for a given realization $\theta$ of the parameters. The symbols $KL$ and $\chi^2$ refer to the Kullback-Leibler and Chi-square divergence between two probability measures, respectively. A proof of the inequality \eqref{PAC} can be found in \citep{mmafGL}.

\subsection{Choice of a based on the $\theta$-lex decay rate}
\label{sec:4.3}

For both the 2D and 3D raster datasets, it is assumed that an STOU or an MSTOU generates the data. Then, the PAC-Bayesian bound \eqref{PAC} guides the design of the embedding by ensuring that it addresses the decay rate of the $\theta$-lex coefficients, using the following selection rules: for fixed $p$, the smallest integer value of $a$ such that $\tilde{\theta}_{lex}(r) \sim \exp(-\lambda (a-p)) = \mathcal{O}\left(\frac{1}{m} \right)$ or $\tilde{\theta}_{lex}(r) \sim (a-p)^{-\lambda} = \mathcal{O}\left(\frac{1}{m} \right)$ is chosen, where $m$ is the size of the training dataset and $\lambda$ is the decay rate of the $\theta$-lex coefficients. The difference in the decay follows from the different shapes of the STOU and the MSTOU, which exhibit exponential and power-decaying autocovariance functions, respectively. The constraints have the following form
\begin{equation}
	\label{selectionrule}
	\left\{
	\begin{aligned}
		& -\lambda(a-p) - \ln\left( \frac{1}{2m} \right) \leq 0, \quad \mbox{for STOU},\\
		& -\lambda\ln(a-p) - \ln\left( \frac{1}{2m} \right) \leq 0, \quad \mbox{for MSTOU}.\\
	\end{aligned}
	\right.
\end{equation}
In this scenario, the WLS estimator is proposed to estimate $\lambda$, which governs the shape of the decay of the $\theta$-lex coefficients. 

In the first case, when $d=1$, thanks to the bound \eqref{eq:thetabound1d}, which involves the covariances of the random field $\textbf{Z}$ along the spatial dimension, it is possible to obtain the following relationships.
\begin{equation*}
	\theta_{lex}(r) =
	\left\{
	\begin{array}{ll}
		\mathcal{O}\left(\exp\left(-\frac{A\min(2,c)}{2c} r\right)\right),	 & {\textrm{\small for the STOU,}}\\
		\mathcal{O}\left( r^{-\frac{(\alpha-2)}{2}} \right), & {\textrm{\small for the MSTOU,}}
	\end{array}
	\right. \qquad \forall \, r>0,
\end{equation*}
It follows that the decay rate of the $\theta$-lex coefficients has the following expression:
\begin{equation}
	\label{1disotropicthetadecay}
	\begin{split}
		\lambda := & \frac{A\min(2,c)}{2c}, \qquad \forall \, A,c\in\R_+,  \quad {\textrm{\small for STOU,}}\\
		\lambda := & \frac{(\alpha-2)}{2}, \qquad \forall \, \alpha>2, \quad {\textrm{\small for MSTOU.}}
	\end{split}
\end{equation}
The WLS of the spatial variogram is then used to estimate the parameter $\lambda$ governing the decay rate of the $\theta$-lex coefficients for both the STOU and MSTOU.

\begin{Corollary}
	\label{corollary1}
	\upshape
	Let $\xi_0\in\Xi$ be the true parameter vector, and define $T:\R_+^3 \rightarrow \R^3_+,$ $\xi=(A, c, Var(\Lambda^{\prime})) \mapsto T(\xi) := (\lambda, c, Var(\Lambda^{\prime}))$, where $\lambda = \frac{A\min(2,c)}{2c}$ in the case of the STOU, or $T:(2,\infty)\times\R_+^3\rightarrow(2,\infty)\times\R_+^3,$ $\xi= (\alpha, \beta, c, Var(\Lambda^{\prime}))\mapsto T(\xi):=(\lambda, \beta, c, Var(\Lambda^{\prime}))$, where $\lambda =\frac{\alpha-2}{2}$ in the case of the MSTOU. 
	
	Under the assumptions of Corollary \ref{CLT1d} and under the additional assumption that $c_0\neq 2$ in the case of the STOU, for both the STOU and MSTOU holds that
	\begin{equation*}
		a_n^{1/2}(T(\hat{\xi}_n)-T(\xi_0)) \overset{d}{\rightarrow}  N(0,\nabla T(\xi_0)^{\prime} \Sigma_V(\xi_0) \nabla T(\xi_0)), \; n \rightarrow \infty.
	\end{equation*}
\end{Corollary}

In the second case, when $d=2$, the bound used comes from Eq. \eqref{thetabound2-dimensional}, and the decay rate of the $\theta$-lex coefficients can be expressed in terms of the parameters involved in these representations. 
\begin{equation*}
	\theta_{lex}(r) \simeq
	\left\{
	\begin{array}{ll}
		\mathcal{O} \left( \exp\left(- \frac{A\min\left(1,1/c\right)\min\left(1,c/\sqrt{2}\right)}{2c\sqrt{3(1+c^2)}} r \right)\right), & {\textrm{\small for the STOU,}}\\
		\mathcal{O} \left(   r ^{-\frac{\alpha-3}{2}}\right), & {\textrm{\small for the MSTOU,}} 
	\end{array}
	\right. \qquad \forall \, r>0,
\end{equation*}
so that the decay rate of the $\theta$-lex coefficients have the following expression:
\begin{equation}
	\label{2disotropicthetadecay}
	\begin{split}
		\lambda = & \frac{A\min\left(1,1/c\right)\min\left(1,c/\sqrt{2}\right)}{2c\sqrt{3(1+c^2)}}, \qquad \forall \, A,c,\kappa\in\R_+,  \quad {\textrm{\small for STOU,}}\\
		\lambda = & \frac{\alpha-3}{2}, \qquad \forall \, \alpha>3, \quad {\textrm{\small for MSTOU.}}
	\end{split}
\end{equation}
The WLS of $2\gamma^*(\tau,\upsilon;\xi^*)$ is used to estimate the parameters involved in the decay rate of the $\theta$-lex coefficients $\lambda$ for both STOU and MSTOU.

\begin{Corollary}
	\label{corollary2}
	\upshape
	Let $\xi^*_0\in\Xi^*$ be the parameter vector estimated by employing the estimator \eqref{empWLSErepr1}, and define $T:\R_+^4 \rightarrow \R^4_+,$ $\xi^*=(A, c, Var(\Lambda^{\prime}),\kappa_1) \mapsto T(\xi^*) := (A, c, Var(\Lambda^{\prime}),\lambda)$, where 
	\begin{equation*}
		\lambda = \frac{A \min\left(1, 1/c \right) \min\left(1, c/\sqrt{2} \right)}{2c\sqrt{3(1+c^2)}}
	\end{equation*}
	in the case of the STOU, or $T:(3,\infty) \times \R_+^5 \rightarrow (3,\infty) \times \R_+^5,$ $\xi^*= (\alpha, \beta, c, Var(\Lambda^{\prime}),\kappa_1,\kappa_2)\mapsto T(\xi^*):=(\lambda, \beta, c, Var(\Lambda^{\prime}),\kappa_1, \kappa_2)$, where $\lambda =\frac{\alpha-3}{2}$ in the case of the MSTOU. 
	
	Under the assumptions of Corollary \ref{CLT1d} and under the additional assumption that $c_0\neq 2$ in the case of the STOU, for both the STOU and MSTOU holds that
	\begin{equation*}
		a_n^{1/2}(T(\hat{\xi}_n)-T(\xi_0)) \overset{d}{\rightarrow}  N(0,\nabla T(\xi_0)^{\prime} \Sigma_V(\xi_0) \nabla T(\xi_0)), \; n \rightarrow \infty.
	\end{equation*}
\end{Corollary}

\section{Application: parameter estimation for 2m temperature forecasting}
\label{sec:5}
This section starts with a detailed overview of the MMAF-guided learning workflow, followed by a rigorous definition of the evaluation metrics used to assess the quality of the ensemble forecast obtained during inference, the last step of MMAF-guided learning. A comprehensive description of all datasets used in the experiments is then provided. Finally, the results of the experiments run in both the 2D and 3D settings are presented and discussed.

\subsection{Evaluation Metrics}
\label{sec:5.1}
For every data set, $t_0=0$ is fixed throughout. At each spatial location $x^r\in\mathbb{L}$, with $r=1,\ldots, R$, and for time $ia$ where $i=m+1,$ $\ldots, $ $ \lfloor \frac{N}{a} \rfloor$, one can compute the ensemble forecasts over several time horizons, up to $H \in \{0,\ldots, \lfloor \frac{N}{a} \rfloor - i \}$ horizons. The corresponding ensemble forecast, built from $J$ members across $H$ horizons for the spatial location $x^r$, is denoted by $[ (h_{\theta^{r,1}}(X_{i+h}^r),\ldots,$ $h_{\theta^{r,J}}(X_{i+h}^r) ) ]_{h=0}^H$, while $Y_{i+h}^r$ denotes the observed value of the underlying MMAF $\textbf{Z}$ at the spatial-temporal point $((i+h)a,x^r)$. Two evaluation metrics are used in our analysis. The first is the Mean Squared Error (MSE), a deterministic metric defined for each time horizon $h$ as
\begin{align*}
	MSE_h(h_{\theta}) = \frac{1}{R} \sum_{r=0}^{R} \frac{1}{J} \sum_{j=1}^{J} (h_{\theta^{r,j}}(X_{i+h}^r)-Y_{i+h}^r)^2.
\end{align*}
The second metric used is the CRPS, a probabilistic measure that assesses both the calibration and sharpness of ensemble forecasts, see \citep{gneiting05,gneiting07}. It is written here in terms of the cumulative distribution function of the predictive distribution $\mathbb{P}( \textbf{Y}_{i+h}^r| \textbf{X}_{i+h}^r = X_{i+h}^r)$, for a fixed time horizon $h$ and spatial location $x^r$. This metric makes it possible to check whether the ensemble forecast $\left(h_{\theta^{r,1}}(X_{i+h}^r),\ldots,h_{\theta^{r,J}}(X_{i+h}^r) \right)$ agrees with the observed value $Y_{i+h}^r$, and is given by
\begin{equation}
	\label{theocrps}
	CRPS\Big(\mathbb{P}(\textbf{Y}_{i+h}^r|\textbf{X}_{i+h}^r=X_{i+h}^r),Y_{i+h}^r\Big) = \mathbb{E}[\textbf{Y}-Y_{i+h}^r] - \frac{1}{2}\mathbb{E}[\textbf{Y} - \textbf{Y}^{\prime} ],
\end{equation}
where $\textbf{Y}$ and $\textbf{Y}^{\prime}$ are independent random variables following the (conditional) predictive distribution $\mathbb{P}(\textbf{Y}_{i+h}^r|\textbf{X}_{i+h}^r=X_{i+h}^r)$. Since this distribution is not directly available within our framework, we instead use the empirical version of (\ref{theocrps}), defined as
\begin{equation*}
	\widehat{CRPS^r_h}(h_{\theta}) = \left( \frac{1}{J}\sum_{j=1}^J |h_{\theta^{r,j}}(X_{i+h}^r) - Y_{i+h}^r| - \frac{1}{J^2}\sum_{j_1=1}^J\sum_{j_2=1}^J |h_{\theta^{r,j_1}}(X_{i+h}^r) - h_{\theta^{r,j_2}}(X_{i+h}^r)| \right),
\end{equation*}
where $\left(h_{\theta^{r,1}}(X_{i+h}^r),\ldots,h_{\theta^{r,J}}(X_{i+h}^r) \right)$ denotes the ensemble forecast produced for the $r$-th spatial location. In addition, all MSE and CRPS values shown in the tables that follow are averages taken over all time horizons considered.

\subsection{Training and inference}
\label{sec:5.2}

The optimization routine selects the generalised posterior distribution $\hat{\rho}$ minimising the following target function, which is obtained from the right-hand side of the PAC-Bayesian bound (\ref{PAC}), see \cite{BCP26} for further details on its derivation.

\begin{align}
	\label{target}
	\rho[r(h_\theta)] +  \frac{KL(\rho,\pi) + [(2KL(\rho,\pi)+1) (\pi[Lip(h_\theta)]D+1)]^{1/2}}{\sqrt{m}},
\end{align}
with $\pi$ being a multivariate Gaussian distribution with a diagonal covariance matrix. 

After the optimisation, the choice of the covariance matrix shaping $\pi$ above is validated by minimizing the average CRPS score on the validation set.

Inference is performed by using different draws from the obtained generalised posterior distribution $\hat{\rho}$ and using them to evaluate the SFNN $h_{\theta}(\cdot)$ on the inputs $X_i$ for $i=m+1,...,\lfloor \frac{N}{a} \rfloor$, generating a multi-horizon ensemble. 
The ensemble is determined using new input data for each future time horizon of interest, akin to well-established weather forecasting routines. For a fixed spatial position $x$ and horizon $h\in\left\{ 0, \ldots, \lfloor \frac{N}{a}\rfloor-i \right\}$ for $i=m+1,\ldots,\lfloor \frac{N}{a}\rfloor $, the ensemble is considered to approximate a sample from a distribution that approximates $\mathbb{P}(\textbf{Y}_{i+h} | \textbf{X}_{i+h} = X_{i+h})$, which is unknown and, in general, non-Gaussian. Indeed, in MMAF-guided learning, to obtain a multi-horizon ensemble forecast, it is enough to evaluate the SFNN $h_{\theta}(\cdot)$ using different initial conditions $X_i$ for $i=m+1,\ldots,\lfloor \frac{N}{a} \rfloor$, without performing the training again, once the reference distribution has been validated.

\subsection{Dataset: ERA5 hourly temperature data on 2 meter level}
\label{sec:5.3}
ERA5 is the fifth generation of ECMWF (European Centre for Medium-Range Weather Forecasts) atmospheric reanalysis, produced by the Copernicus Climate Change Service (C3S) \cite{ERA5}, and it provides a 3-dimensional raster dataset consisting of hourly records of the temperature 2 meters above the ground, in Kelvin. A regular portion of the raster is selected, corresponding to the time interval from January 1st 2016, to December 31st, 2025, over a $0.25^\circ $ $\times $ $ 0.25^\circ$-gridded sub-region of southern America, consisting of the square defined by the spatial locations having coordinates (82.5W,57.5W,12.5N,12.5S). This region is home to the Earth's largest rainforest, which plays a crucial role in mitigating climate change, making it a significant case study.

The data is first preprocessed to remove any deterministic component. It is assumed that, for all $(t,x)\in \R\times\R^d$, the function $\mu_t(x)$ in \eqref{Ztrend} has the following form
\begin{equation*}
	\begin{split}
		\mu_t(x) = & a_{time}(x_1,x_2)^\prime(t,1) +  a_{s}^{(1)}(t,x_1)^\prime(x_2,1) + a_{s}^{(2)}(t,x_2)^\prime(x_1,1) \\
		& + s_{day}(t,x) +s_{year}(t,x),
	\end{split}
\end{equation*}
where $a_{time}(x_1,x_2)$, $a_{s}^{(1)}(t,x_1)$ and $a_{s}^{(2)}(t,x_2)$ are functions from $\R^2$ to $\R^2$, and the term $a_{time}(x)^\prime(t,1) + a_{s}^{(1)}(t,x_1)^\prime(x_2,1) + a_{s}^{(2)}(t,x_2)^\prime(x_1,1)$ consists of a sum of piecewise-linear trend components along each of the raster coordinates, in line with \citep{HA21}, while $s_{day}(t,x),s_{year}(t,x)$ correspond to the daily and annual seasonal components, respectively, modeled via harmonic regression \citep{HR73}: 
\begin{equation*}
	\begin{split}
		& s_{day}(t,x):= \sum_{i=1}^3 s^1_{day,i}(x) \sin\left(\frac{2\pi i}{24}t\right) + s^2_{day,i}(x) \cos\left(\frac{2\pi i}{24}t\right), \\
		& s_{year}(t,x):= \sum_{i=1}^5 s^1_{year,i}(x) \sin\left(\frac{2\pi i}{8760}t\right) + s^2_{year,i}(x) \cos\left(\frac{2\pi i}{8760}t\right).
	\end{split}
\end{equation*}

The obtained dataset is further divided into training, validation and test set. The data up to 00:00 on 31 October 2025 (not included) is used for the training set, and the remaining data compose the validation and test set according to the input-output sequence defined in Sect. \ref{sec:4.2}.

\subsection{Results discussion}
\label{sec:5.4}
A detailed analysis of the methodology's performance for 3-dimensional data is provided. We refer to each feed-forward architecture by $w^\ell$, assuming that the hidden layers have the same width, that is, $w:=n_1=\ldots=n_{\ell}$, following the notation of \cite{BCP26}, and $\ell$ is the number of hidden layers. In our study, four networks are considered, denoted by $10^2$, $10^5$, $30^2$ and $100^2$, and the training routine is performed in parallel across all spatial coordinates. Batch learning is employed, with batch size varying according to the case study and model selection, while the parameter initialisation follows \citep{BCP26}, as reported in Table \ref{tab:params}.

We test both the 2D and 3D methodologies: the first one is tested over a 2D subset of 2mT corresponding to the temperatures for all $95$ longitudes in the dataset over the equatorial line, while the second one is tested over the region described in Sect. \ref{sec:5.3}.

Note that in \cite{BCP26}, the authors already provide an experimental study for the 2D STOU model, over a similar dataset (different preprocessing and different spatial locations): however, the results presented there cannot be compared with the ones proposed in this work, since the experimental setups are substantially different.  

The experiments were run on a machine with access to 256GB RAM, 48 GB NVIDIA A40, and 2 AMD EPYC 7313 16-Core Processors. 


\begin{table}[H]
	\begin{center}
		\text{\textbf{MMAF-guided learning parameters}}\\
	\end{center}
	\centering
	\small
	\resizebox{0.79\columnwidth}{!}{
		\begin{tabular}{c c|ccccc|ccc}
			\toprule
			& & a & p & c & $\lambda$ & m & Epochs & $\epsilon$ & $\delta$\\
			\midrule
			\multirow{2}{*}{2D} & STOU & 118 & 1 &  1.8911 & 0.0591  & 500 & 5000 & 3 & 0.025\\ 
			& MSTOU & 12 & 1 & 2.4836 & 2.8924 & 500 & 360 & 3 & 0.025\\
			\midrule
			\multirow{2}{*}{3D} & STOU & 65 & 1 & 0.8062 & 0.0780 & 500 & 2500 & 3 & 0.025\\
			& MSTOU & 7 & 1 & 2.6967 & 4.5055 & 500 & 200 & 3 & 0.025\\
			\bottomrule
	\end{tabular}}
	\caption{Parameters used for MMAF-guided learning in the proposed experiments: $a$ comes from the selection rule \ref{selectionrule}, $c$ and $\lambda$ result from the variogram-based WLS estimation, and the remaining parameters are tuned according to \citep{BCP26}.}
	\label{tab:params}
\end{table}

\begin{table}[H]
	\begin{flushleft}
		\text{\textbf{2m Temperatures: 2D case}}\\
	\end{flushleft}
	
	\centering
	\small
	\resizebox{0.99\columnwidth}{!}{
		\begin{tabular}{c c|ccc|ccc}
			\toprule
			\multicolumn{2}{c}{} & \multicolumn{3}{c}{\textbf{Validation}} & \multicolumn{3}{c}{\textbf{Test}} \\
			Model & Architecture & $\pi$ & CRPS & MSE & Horizons & CRPS & MSE  \\
			\hline
			\multirow{4}{*}{STOU}
			& $[10^2]$ & $N(0,1/10)$ & 0.1318 & 0.1279 & 12 & 0.1441 & 0.1421\\
			& $[10^5]$ & $N(0,1/15)$ & 0.1286 & 0.0827 & 12 & 0.1470 & 0.1014\\
			& $[30^2]$ & $N(0,1/25)$ & 0.1272 & 0.0924 & 12 & 0.1436 & 0.1077\\
			& $[100^2]$ & $N(0,1/50)$ & 0.1301 & 0.0978 & 12 & 0.1428 & 0.1113\\
			\midrule
			\multirow{4}{*}{MSTOU}
			& $[10^2]$ & $N(0,1/15)$ & 0.0883 & 0.0561 & 99 & 0.1468 & 0.1038\\
			& $[10^5]$ & $N(0,1/20)$ & 0.0907 & 0.0435 & 99 & 0.1529 & 0.0898\\
			& $[30^2]$ & $N(0,1/35)$ & 0.0868 & 0.0433 & 99 & 0.1485 & 0.0913\\
			& $[100^2]$ & $N(0,1/50)$ & 0.0934 & 0.0719 & 99 & 0.1433 & 0.1208\\
			\bottomrule
			
	\end{tabular}}
	\caption{Comparison of the validated models with the lowest CRPS, over forecasting time horizons spanning 49 days over the test set, between different architectures: 2D case.}
	\label{tab:bestofthebest2d}
\end{table}

\begin{figure}[!htbp]
	\centering
	\captionsetup{justification=centering}
	\resizebox{.95\textwidth}{!}{%
		\begin{tabular}{c}
			\includegraphics[width=.45\textwidth]{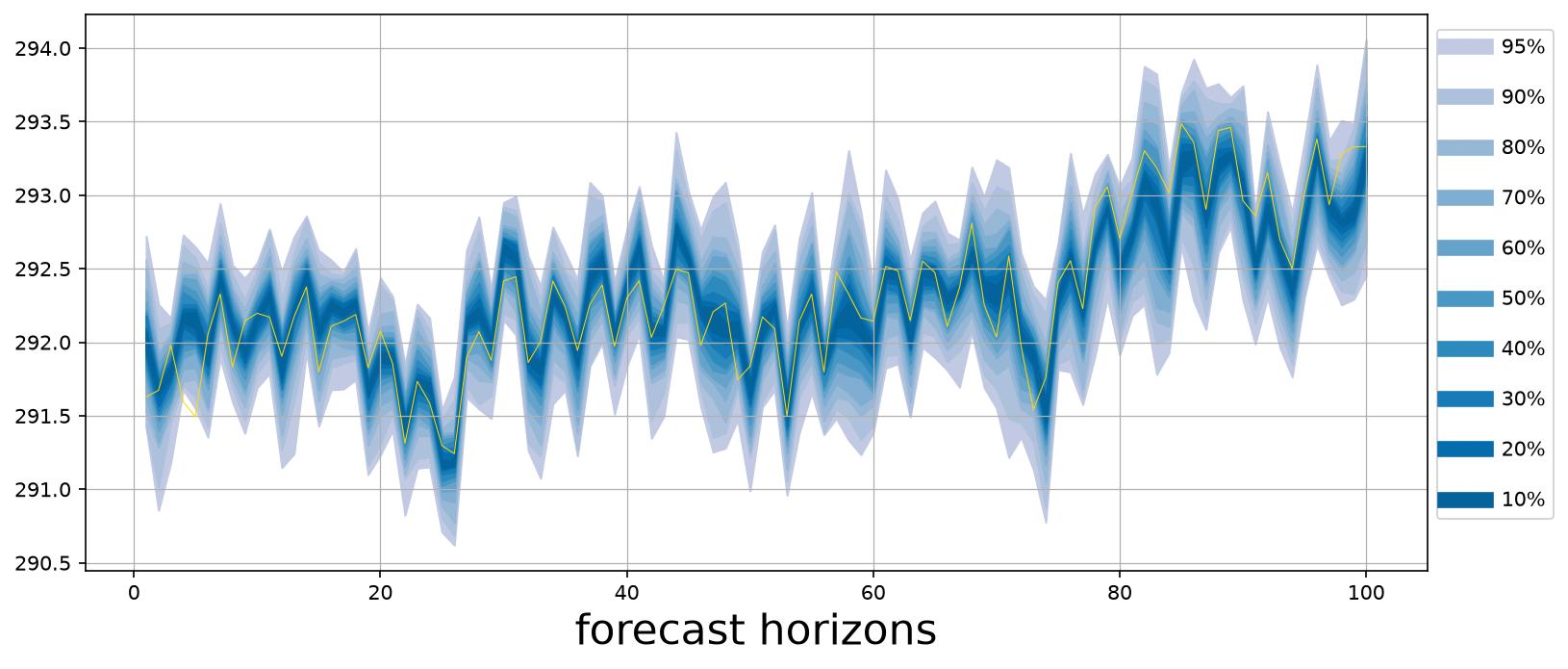}%
		\end{tabular}%
	}
	\caption{Comparison of ensemble forecasts generated using SFFN $[100^2],\pi\sim N(0,1/45)$, for the $1$st spatial coordinate in our study, respectively, across $99$ horizons versus the test dataset in gold. The percentages in the legend indicate the quantile ranges of the ensemble forecasts.}
	\label{fig:rankhist}
\end{figure}

In accordance with the STOU model, a similar behaviour for MSTOU is observed: the ensemble forecast remains calibrated along the time horizon of the test set, as can be observed in Tab. \ref{tab:bestofthebest2d} and Fig. \ref{fig:rankhist}, where the CRPS values do not worsen; moreover, the quantile ranges do not broaden for a bigger time horizon, implying that the model performance is not degrading over time.

In Table \ref{tab:bestofthebest2d}, the validated reference distribution for each architecture under the two variogram models is reported: in the columns related to the Validation of our methodology, the value of the selected reference distribution is reported, along with the corresponding CRPS and MSE. In the Test columns, the corresponding CRPS and MSE values are reported: the first is averaged across both spatial positions and time horizons, and the second is averaged across time horizons. It is observed that the values of the CRPS and MSE over the validation and test sets are comparable between setups; this suggests that both assumptions about the underlying model are suitable and can be used to investigate the dependence behaviour in short and long time ranges.

\begin{table}[H]
	\begin{flushleft}
		\text{\textbf{2m Temperatures: 3D case}}\\
	\end{flushleft}
	
	\centering
	\small
	\resizebox{0.99\columnwidth}{!}{
		\begin{tabular}{c c|ccc|ccc}
			\toprule
			\multicolumn{2}{c}{} & \multicolumn{3}{c}{\textbf{Validation}} & \multicolumn{3}{c}{\textbf{Test}} \\
			Model & Architecture & $\pi$ & CRPS & MSE & Horizons & CRPS & MSE  \\
			\midrule
			\multirow{4}{*}{STOU}
			& $[10^2]$ & $N(0,1/5)$ & 0.3010 & 0.9476 & 21 & 0.3217 & 1.1304\\
			& $[10^5]$ & $N(0,1/10)$ & 0.3115 & 0.3973 & 21 & 0.3388 & 0.4750\\
			& $[30^2]$ & $N(0,1/15)$ & 0.2906 & 0.5129 & 21 & 0.3115 & 0.6243\\
			& $[100^2]$ & $N(0,1/30)$ & 0.2893 & 0.5621 & 21 & 0.3085 & 0.6857\\
			\midrule
			\multirow{4}{*}{MSTOU}
			& $[10^2]$ & $N(0,1/10)$ & 0.2484 & 0.4116 & 99 & 0.3010 & 0.5848\\
			& $[10^5]$ & $N(0,1/10)$ & 0.2590 & 0.3296 & 99 & 0.3198 & 0.4522\\
			& $[30^2]$ & $N(0,1/20)$ & 0.2461 & 0.4172 & 99 & 0.2968 & 0.5973\\
			& $[100^2]$ & $N(0,1/45)$ & 0.2458 & 0.4014 & 99 & 0.2965 & 0.5801\\
			\bottomrule
	\end{tabular}}
	\caption{Comparisons of the validated models with the lowest CRPS, with time horizons spanning 24 days over the test set, between different architectures: 3D case.}
	\label{tab:bestofthebest3d}
\end{table}

Table \ref{tab:bestofthebest3d} reports the values of the CRPS and MSE on the validation and test sets for the 3D case: again, the first is averaged across both spatial positions and time horizons; the second is averaged across time horizons. As in the 2D case, there are no meaningful differences in the evaluation metrics on the test set, suggesting once more that both underlying models are suitable.

\begin{figure}[!htbp]
	\centering
	\captionsetup{justification=centering}
	
	\resizebox{.95\textwidth}{!}{%
		\includegraphics[width=\textwidth]{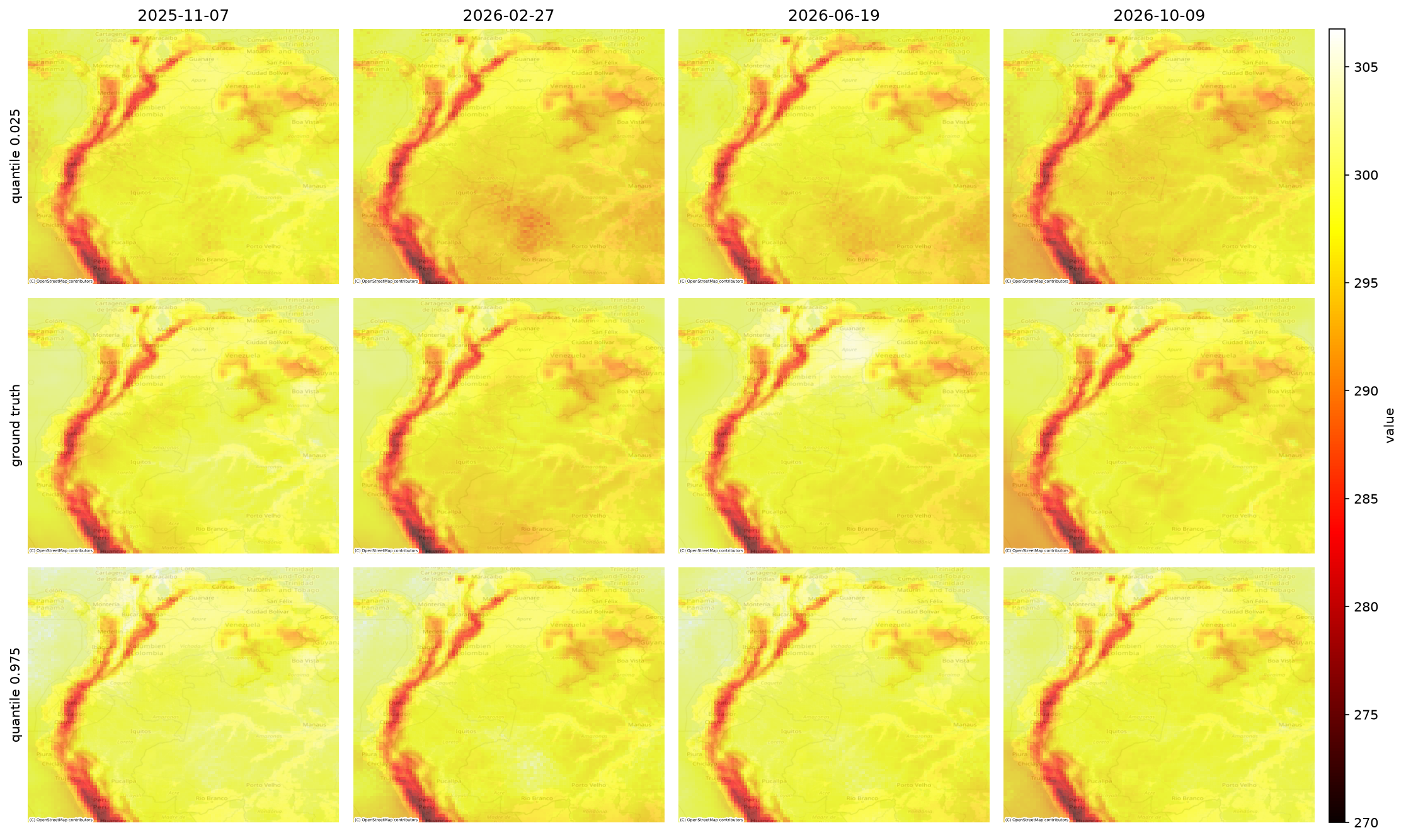}
	}
	\caption{\footnotesize{Model: MSTOU,\\ SFFN: $[100^2],\pi\sim N(0,1/45)$.\\Predictions of the 2m temperature at time 07:00 GMT, across the year.\\Top to bottom: 2.5\% quantile map, ground truth, 97.5\% quantile map.\\
			Left to right: November, February, June, October.}}
	\label{qplot}
\end{figure}

Figure \ref{qplot} shows the quantile maps of levels $2.5\%$ and $97.5\%$, respectively, obtained by the best model in Tab. \ref{tab:bestofthebest3d} for the surface temperature (including trend and seasonal components) at four different horizons, over the whole spatial raster, and we compare them to the ground truth raster. The first horizon lies within the test set, and the other three are chosen as the corresponding date in different seasons. Indeed, the methodology is tested on data outside the test set to assess its predictions on new data without further training. These data are preprocessed according to Sect. \ref{sec:5.3}.

As can be observed, the quantile maps show high similarity for each season: this suggests sharpness of the generalised posterior distribution, since the quantile ranges are tight around the temperature level, and also calibration, since that level is exactly the real temperature value to be predicted. Furthermore, this suggests also that the time of the year at which forecasts are performed has no impact, either positive or negative, on their quality.

\section{Conclusions}
\label{sec:6}
This work extends the MMAF-guided learning methodology from \cite{BCP26} to the 3D case by providing a consistent estimator for the sum of the temporal and spatial variograms, which ultimately estimates the autocovariance structure of the underlying model under two choices for the latter (STOU and MSTOU). Experiments show that the methodology retains the same performance in the three-dimensional case, and that changing the underlying model allows assessment of short-range dependence. Future directions include extending the work to treat possibly non-stationary data at each stage of the methodology. This is a promising research direction and will be central to upcoming work. 

\vspace{-0.2cm}

\section*{Declarations}
\scriptsize
\textbf{Fundings}
This work is supported by the German Research Foundation (DFG) through the research grant GZ:CU 512/1-1.
\\
\textbf{Conflict of interests}
Not applicable
\\
\textbf{Data availability} 
All data used are publicly available at \url{https://cds.climate.copernicus.eu/datasets}.
\\
\textbf{Code availability}
All code used to obtain results in this manuscript is available at \url{https://github.com/HerrBocio/mmaf_guided_learning}.


\section*{Supplementary material: 3-dimensional case}
\label{sec:A}
This section explains the calculations behind bounds \eqref{sandwichSTOUl}, \eqref{sandwichSTOUu}, \eqref{sandwichMSTOUl} and \eqref{sandwichMSTOUu}, which enable specific representation of the STOU and MSTOU spatial variogram. They are obtained from two bounds of the autocovariance function of both the STOU and MSTOU random fields presented in Sect. \ref{sec:A.1}. Section \ref{sec:A.2} employs the calculation to obtain the lower bounds, while Sect. \ref{sec:A.3} demonstrates how to obtain the upper bounds.

\subsection*{Choice of the parametric family for spatial varigoram}
\label{sec:A.1}
Regarding the STOU, for all $r>0$ it holds that
\begin{equation}
	\label{sandwichSTOUl}
	\begin{split}
		&Cov\left(Z_0(0,0),Z_0\left(\hat{\psi}(r),\hat{\psi}(r)\right)\right)\geq Var(\Lambda^{\prime}) \frac{\pi c^2}{16A^3}\times\\
		& \exp\left\{ -\frac{2A}{\min\left(1,c/\sqrt{2}\right)} |\hat{\psi}(r)|\right\}p_2\left( \frac{2A}{\min\left(1,c\sqrt{2}\right)} |\hat{\psi}(r)| \right),
	\end{split}
\end{equation}
and
\begin{equation}
	\label{sandwichSTOUu}
	\begin{split}
		&Cov\left(Z_0(0,0),Z_0\left(\hat{\psi}(r),\hat{\psi(r)}\right)\right)<Var(\Lambda^{\prime}) \frac{\pi c^2}{16A^3}\times\\
		& \exp \left\{ -\frac{\sqrt{2}A}{c} |\hat{\psi}(r)|\right\}p_1\left( \frac{\sqrt{2}A}{c} |\hat{\psi}(r)| \right),
	\end{split}
\end{equation}
where $p_1(r)$ and $p_2(r)$ are two polynomials of degree 1 and 2, respectively. Regarding the MSTOU, for all $r>0$ it holds that
\begin{equation}
	\label{sandwichMSTOUl}
	\begin{split}
		&Cov\left(Z_0(0,0),Z_0\left(\hat{\psi}(r),\hat{\psi}(r)\right)\right) \geq Var(\Lambda^{\prime}) \frac{\pi c^2 \beta^{3}}{16\Gamma(\alpha)}\times\\
		&\left[ \Gamma(\alpha-3) \left( \frac{2}{\beta\min\left(1,c/{\sqrt{2}}\right)} |\hat{\psi}(r)| + 1 \right)^{-(\alpha-3)}\right. \\
		&+\left. \frac{2 \Gamma(\alpha-2)}{\min\left(1,c/{\sqrt{2}}\right)}  \left(\frac{2}{\beta\min\left(1,c/{\sqrt{2}}\right)}|\hat{\psi}(r)|+1 \right)^{-(\alpha-2)}|\hat{\psi}(r)| \right.\\
		&\left. + \frac{2 \Gamma(\alpha-1)}{\min\left(1,c/{\sqrt{2}}\right)^2}  \left(\frac{2}{\beta\min\left(1,c/{\sqrt{2}}\right)}|\hat{\psi}(r)|+1 \right)^{-(\alpha-1)}|\hat{\psi}(r)|^2 \right].
	\end{split}
\end{equation}
and
\begin{equation}
	\label{sandwichMSTOUu}
	\begin{split}
		& Cov\left(Z_0(0,0),Z_0\left(\hat{\psi}(r),\hat{\psi}(r)\right)\right) <Var(\Lambda^{\prime}) \frac{\pi c^2\beta^{3}}{16\Gamma(\alpha)}\times\\
		&\left[ \Gamma(\alpha -3) \left( \frac{\sqrt{2}}{\beta c}|\hat{\psi}(r)| + 1\right)^{-(\alpha - 3)} \right.\\
		&\left.+ \frac{\sqrt{2}\Gamma(\alpha-2)}{c}  \left( \frac{\sqrt{2}}{\beta c}|\hat{\psi}(r)| + 1\right)^{-(\alpha - 2)}|\hat{\psi}(r)| \right],
	\end{split}
\end{equation}

\subsection*{Lower bound calculations}
\label{sec:A.2}
Let's start by defining the following quantities.
\begin{equation}
	\label{SandwichSet}
	\begin{split}
		\psi & :=  \frac{r\min\left(1,1/c\right)}{\sqrt{3(1+c^2)}},\\
		\hat{\psi} & := \psi\min\left(1,c/\sqrt{2}\right) = \frac{r\min\left(1,1/c\right)}{\sqrt{3(1+c^2)}} \min\left(1,c/\sqrt{2}\right),\\
		\phi & := \frac{r}{ \sqrt{3(1+c^2)} }
	\end{split}	
\end{equation}
Let $\Lambda$ be an $\R$-valued L\'evy basis with characteristic triplet $(\gamma, \sigma^2,\nu,\pi)$  and $\textbf{Z}=(\textbf{Z}_t(x))_{(t,x)\in\R\times\R^2}$ be either the STOU or the MSTOU, defined by Eq. \eqref{def:stou} and \eqref{def:mstou} respectively. If $\textbf{Z}$ has zero-mean and finite second moments, then Eq. \eqref{thetabound2-dimensional} implies that $\textbf{Z}$ is $\theta$-lex-weakly dependent and
\begin{equation*}
	\theta_{lex}(r) \leq 2 \left( \int_H \int_{A_0(0,0) \cap V_{(0,0)}^{\psi}} Var\left(\Lambda^{\prime}\right) \exp(2As) \, d\xi ds\pi(dA) \right)^{\frac{1}{2}}.
\end{equation*}	
In order to calculate the lower bounds for both the STOU and MSTOU models, let 
\begin{equation*}
	V_m(c) := \frac{ \left( \Gamma\left( \frac{1}{2} \right)c \right)^m }{ \Gamma\left( \frac{m}{2}+1 \right) }
\end{equation*}
be the volume of the $m$-dimensional ball with radius $c$ (remember that $\Gamma\left( 1/2 \right) = \sqrt{\pi} \mbox{ and } \Gamma(2)=1$), and let's consider the STOU random field \eqref{def:stou}. If $c\in(0,1)$
\begin{equation*}
	\begin{split}
		& \int_H \int_{A_0(0,0) \cap V_{(0,0)}^{\phi }} \exp(2As) \, d\xi ds\pi(dA) \\
		& = \frac{\pi c^2}{4A^3} \exp\left\{ - \frac{2A}{\sqrt{3(1+c^2)}}r \right\} \left( 1 + \frac{2A}{\sqrt{3(1+c^2)}}r  + \frac{2A^2}{3(1+c^2)}r^2\right)\\
		& = \frac{\pi c^2}{4A^3} \exp\left\{ - \frac{2A}{\sqrt{3(1+c^2)}}r  + \log\left[1 + \frac{2A}{\sqrt{3(1+c^2)}}r + \frac{2A^2}{3(1+c^2)}r^2 \right] \right\},
	\end{split}
\end{equation*}
and if $c>1$, then
\begin{equation*}
	\begin{split}
		& \int_H \int_{A_0(0,0) \cap V_{(0,0)}^{\phi }} \exp(2As) \, d\xi ds\pi(dA) \\
		& = \frac{\pi c^2}{4A^3} \exp\left\{ - \frac{2A}{c\sqrt{3(1+c^2)}}r \right\} \left( 1 + \frac{2A}{c\sqrt{3(1+c^2)}}r + \frac{2A^2}{3c^2(1+c^2)}r^2\right)\\
		& = \frac{\pi c^2}{4A^3} \exp\left\{ - \frac{2A}{c\sqrt{3(1+c^2)}}r + \log\left[ 1 + \frac{2A}{c\sqrt{3(1+c^2)}}r + \frac{2A^2}{3c^2(1+c^2)}r^2 \right]\right\}.
	\end{split}	
\end{equation*}
Please note that these two expressions can be combined using $\min(1,1/c)$, so it is possible to derive a new relationship for all $c\in\R_+$ using $\psi$ instead of $\phi$, which is the following
\begin{equation*}
	\begin{split}
		&\int_H \int_{A_0(0,0) \cap V_{(0,0)}^{\psi}} \exp(2As) \, d\xi ds\pi(dA) \\
		& = \frac{\pi c^2}{4A^3} \exp\left\{ - 2A \frac{\min(1,1/c)}{\sqrt{3(1+c^2)}}r +\log\left[ 1 + 2A \frac{\min(1,1/c)}{\sqrt{3(1+c^2)}}r + 2A^2 \frac{\min^2(1,1/c)}{3(1+c^2)}r^2\right]\right\}.
	\end{split}	
\end{equation*}
Thanks to Eq. \eqref{thetabound2-dimensional}, rewriting the lower bound using $\hat{\psi}$ instead of $\psi$, it holds that
\begin{equation}
	\label{lowerboundcovarianceSTOU}
	\begin{split}
		&Cov\left(Z_0(0,0),Z_0\left(\hat{\psi},\hat{\psi}\right)\right) 
		\geq Var(\Lambda^{\prime}) \frac{\pi c^2}{16A^3} \exp\left\{ -\frac{2A}{\min\left(1,\frac{c}{\sqrt{2}}\right)} |\hat{\psi}| +\mathcal{O}\left( \frac{2A}{\min\left(1,\frac{c}{\sqrt{2}}\right)} |\hat{\psi}| \right)\right\}.
	\end{split}
\end{equation}	
Regarding the MSTOU random field, if $c\in(0,1)$ then
\begin{equation*}
	\begin{split}
		& \int_H \int_{A_0(0,0) \cap V_{(0,0)}^{\phi }} \exp(2As) \, d\xi ds\pi(dA)\\
		& = \frac{\pi c^2 \beta^{\alpha}}{4}  \left( \frac{\Gamma(\alpha -3)}{\Gamma(\alpha)\left(2\frac{r}{\sqrt{3(1+c^2)}} + \beta\right)^{\alpha-3}} + \frac{2\Gamma(\alpha-2)}{\sqrt{3(1+c^2)}\Gamma(\alpha)\left(2\frac{r}{\sqrt{3(1+c^2)}} + \beta\right)^{\alpha-2}}r \right.\\
		& \left. + \frac{2\Gamma(\alpha-1)}{3(1+c^2)\Gamma(\alpha)\left(2\frac{r}{\sqrt{3(1+c^2)}} + \beta\right)^{\alpha-1}} r^2 \right),
	\end{split}	
\end{equation*}
and if $c>1$, then
\begin{equation*}
	\begin{split}
		& \int_H \int_{A_0(0,0) \cap V_{(0,0)}^{\phi }} \exp(2As) \, d\xi ds\pi(dA) \\
		& = \frac{\pi c^2 \beta^{\alpha}}{4} \left( \frac{\Gamma(\alpha -3)}{\Gamma(\alpha)\left(2\frac{r}{c\sqrt{3(1+c^2)}} + \beta\right)^{\alpha-3}} + \frac{2\Gamma(\alpha-2)}{c\sqrt{3(1+c^2)}\Gamma(\alpha)\left(2\frac{r}{c\sqrt{3(1+c^2)}} + \beta\right)^{\alpha-2}}r \right.\\
		& \left. + \frac{2\Gamma(\alpha-1)}{3c^2(1+c^2)\Gamma(\alpha)\left(2\frac{r}{c\sqrt{3(1+c^2)}} + \beta\right)^{\alpha-1}} r^2 \right).
	\end{split}	
\end{equation*}
Once again, it can be seen to note that these two expressions can be combined using $\min(1,1/c)$, so it is possible to derive a new relationship that for all $c\in\R_+$ using $\psi$ instead of $\phi$.
\begin{equation*}
	\begin{split}
		& \int_H \int_{A_0(0,0) \cap V_{(0,0)}^{\psi}} \exp(2As) \, d\xi ds\pi(dA) \\
		& = \frac{\pi c^2 \beta^{\alpha}}{4\Gamma(\alpha)} \left( \Gamma(\alpha-3)\left(\frac{2\min(1,1/c)}{\sqrt{3(1+c^2)}}r+\beta \right)^{-(\alpha-3)} \right.\\
		&+\left. \frac{2 \Gamma(\alpha-2)\min(1,1/c)}{\sqrt{3(1+c^2)}}  \left(\frac{2\min(1,1/c)}{\sqrt{3(1+c^2)}}r+\beta \right)^{-(\alpha-2)}r \right.\\
		&\left. + \frac{2 \Gamma(\alpha-1)\min^2(1,1/c)}{3(1+c^2)}  \left(\frac{2\min(1,1/c)}{\sqrt{3(1+c^2)}}r+\beta \right)^{-(\alpha-1)}r^2 \right).
	\end{split}	
\end{equation*}
Again, thanks to relation \eqref{thetabound2-dimensional}, rewriting the lower bound using $\hat{\psi}$ instead of $\psi$, it holds that
\begin{equation}
	\label{lowerboundcovarianceMSTOU}
	\begin{split}
		& Cov\left(Z_0(0,0),Z_0\left(\hat{\psi},\hat{\psi}\right)\right)\\
		& \geq Var(\Lambda^{\prime}) \frac{\pi c^2 \beta^{3}}{16\Gamma(\alpha)}\left[ \Gamma(\alpha-3) \left( \frac{2}{\beta\min\left(1,c/{\sqrt{2}}\right)} |\hat{\psi}| + 1 \right)^{-(\alpha-3)}\right. \\
		&\left. + \mathcal{O}\left( \left( \frac{2}{\beta\min\left(1,c/{\sqrt{2}}\right)} |\hat{\psi}| + 1 \right)^{-(\alpha-3)}  \right) \right].
	\end{split}
\end{equation}

\subsection*{Upper bound calculations}
\label{sec:A.3}
This section provides the upper bounds for the quantity $Cov\left(Z_0(0,0),Z_0\left(\hat{\psi},\hat{\psi}\right)\right)$ for both STOU and MSTOU, where $\hat{\psi}$ is defined in \eqref{SandwichSet}. Proposition A$.5$ of \citep{mmafGL} gives an expression for $Cov(Z_0(0),Z_t(x))$ for all $(t,x)\in\R\times\R^2$. First of all the following angle in $\R^2$ must be defined. 	

\begin{equation*}
	\theta^*:=\arctan\left( \frac{\hat{\psi} - \sqrt{2(cs)^2-\hat{\psi}^2}}{\hat{\psi} + \sqrt{2(cs)^2-\hat{\psi}^2}} \right).
\end{equation*}
Then the following upper bound holds.
\begin{equation*}
	\begin{split}
		& Cov(Z_0(0,0),Z_0(\hat{\psi},\hat{\psi})) \\
		&= Var(\Lambda^{\prime}) \int_{H} \int_{A_0(0,0)\cap A_0(\hat{\psi},\hat{\psi})} \exp(2As) \,d\xi ds\pi(dA)\\
		& = Var(\Lambda^{\prime}) \left( 2\int_{-\infty}^{-\frac{\hat{\psi}}{c}} \int_{-\theta^*}^{\frac{\pi}{2}+\theta^*} \int_{\frac{\hat{\psi}}{\cos(\theta)+\sin(\theta)}}^{-cs} r e^{2As} \,dr d\theta ds +2\int_{-\frac{\hat{\psi}}{c}}^{-\frac{\hat{\psi}}{\sqrt{2}c}} \int_{\theta^*}^{\frac{\pi}{2}-\theta^*} \int_{\frac{\hat{\psi}}{\cos(\theta)+\sin(\theta)}}^{-cs} r e^{2As} \,dr d\theta ds \right)\\
		& < Var(\Lambda^{\prime}) \left( 2\int_{-\infty}^{-\frac{\hat{\psi}}{\sqrt{2}c}} \int_{-\frac{\pi}{4}}^{\frac{3\pi}{4}} \int_{-\frac{\hat{\psi}}{\sqrt{2}}}^{-cs} r e^{2As} \,dr d\theta ds \right)\\
		(\star)& = Var(\Lambda^{\prime}) e^{-\sqrt{2}A\frac{\hat{\psi}}{c}} \frac{\pi c^2}{16A^3} \left( \frac{\sqrt{2}A}{c}\hat{\psi}+1 \right),
	\end{split}	
\end{equation*}
Thanks to this relationship, it holds that
\begin{equation}
	\label{upperboundcovarianceSTOU}
	\begin{split}
		Cov\left(Z_0(0,0),Z_0\left(\hat{\psi},\hat{\psi}\right)\right) & < Var(\Lambda^{\prime}) \frac{\pi c^2}{16A^3} \exp \left\{ -\frac{\sqrt{2}A}{c} |\hat{\psi}| + \log\left[ 1 + \frac{\sqrt{2}A}{c} |\hat{\psi}| \right] \right\}\\
		&=Var(\Lambda^{\prime}) \frac{\pi c^2}{16A^3} \exp \left\{ -\frac{\sqrt{2}A}{c} |\hat{\psi}| + \mathcal{O}\left( \frac{\sqrt{2}A}{c} |\hat{\psi}| \right) \right\}
	\end{split}
\end{equation}
Now, let's consider the MSTOU model. Thanks to ($\star$) it holds that
\begin{equation*}
	\begin{split}
		&Cov(Z_0(0,0),Z_0(\hat{\psi},\hat{\psi})) \\
		& < \int_0^{\infty} Var(\Lambda^{\prime}) e^{-\sqrt{2}A\frac{\hat{\psi}}{c}} \frac{\pi c^2}{16A^3} \left( \frac{\sqrt{2}A}{c}\hat{\psi} + 1 \right) \frac{\beta^{\alpha}}{\Gamma(\alpha)} A^{\alpha-1} \exp(-\beta A) \, dA\\
		& = Var(\Lambda^{\prime}) \frac{\pi c^2}{16} \frac{\beta^{\alpha}}{\Gamma(\alpha)} \left( \frac{\Gamma(\alpha -3)}{\left( \frac{\sqrt{2}}{c}\hat{\psi} + \beta\right)^{\alpha -3}} + \frac{\sqrt{2}}{c}\frac{\Gamma(\alpha -2)}{\left( \frac{\sqrt{2}}{c}\hat{\psi} + \beta\right)^{\alpha -2}} \hat{\psi} \right).		
	\end{split}	
\end{equation*}
Thanks to this relationship, it holds that
\begin{equation}
	\label{upperboundcovarianceMSTOU}
	\begin{split}
		&Cov\left(Z_0(0,0),Z_0\left(\hat{\psi},\hat{\psi}\right)\right) <\\
		&Var(\Lambda^{\prime}) \frac{\pi c^2\beta^{3}}{4\Gamma(\alpha)} \left[ \Gamma(\alpha -3) \left( \frac{\sqrt{2}|\hat{\psi}|}{\beta c} + 1\right)^{-(\alpha - 3)} + \mathcal{O}\left( \left( \frac{\sqrt{2}|\hat{\psi}|}{\beta c} + 1\right)^{-(\alpha - 3)} \right) \right].
	\end{split}
\end{equation}

\section*{Supplementary material: spatio-temporal lattice}
\label{sec:B}
In this section $|A|$ can be either the Lebesgue measure of a subset of $\R^d$ or the cardinality of a discrete set. Let's consider an amenable group $(G,+)$, that is, a locally compact group such that for any compact set $K\subset G$ and $\delta>0$ there is a compact set $F\subset G$ such that 
\begin{equation*}
	m_L(F\; \Delta \; KF) < \delta m_L(F),
\end{equation*}
where $m_L(\cdot)$ denotes the left Haar measure on $G$ (which is the Lebesegue measure if $G=\R^d$ or the count measure if $G$ is a $d$ dimensional discrete set), and $\Delta$ denotes the symmetric difference of the set $F$ and $KF$, that is,
\begin{align*}
	&KF:=\bigcup_{x\in K} F+x \\
	& F\; \Delta\; KF:= (F\setminus KF) \cup (KF \setminus F) = \bigcup_{x\in K}\left((F\setminus(F+x))\cup((F+x) \setminus F)\right).
\end{align*}
Such a set $F$ is called a $(K,\delta)$-invariant. A sequence $(F_n)_{n\in\N}$ is a F\o lner sequence if fore ever compact $K$ and $\delta>0$ $F_n$ is $(K,\delta)$-invaraint for all $n$ large enough. Moreover, a sequence of sets $F_n$ is said to be a tempered F\o lner sequence if it satisfies the Shulman Condition, that is, for some constant $C>0$
\begin{equation*}
	m_L\left( \bigcup_{k\leq n}F_k^{-1}F_n \right) \leq C m_L(F_n), \qquad \forall n\in\N,
\end{equation*}
where $F_k^{-1}F_n$ indicates the union of the inverse elements of $F_k$ acting on $F_n$ w.r.t $G$.
\begin{Remark}
	\upshape
	Please note that the set $F\; \Delta\; KF$ corresponds to the elements of $F$ that change when translated by all the $K$.
\end{Remark}

\begin{Lemma}
	\label{Folner}
	\upshape
	For every fixed $\upsilon\in\mathbb{L}$, under Assumption \ref{lattices} the  sequence $\mathbb{L} \cap L_n \cap (L_n - \upsilon)$ for all $n\geq 1$ is a F\o lner sequence.
\end{Lemma}

\begin{proof}
	It is a F\o lner sequence since for every $K\subset\mathbb{L}$ compact and $\delta>0$ it holds that
	\begin{align*}
		\frac{|(\mathbb{L} \cap L_n \cap (L_n - \upsilon)) \; \Delta \; K(\mathbb{L} \cap L_n \cap (L_n - \upsilon))|}{|\mathbb{L} \cap L_n \cap (L_n - \upsilon)|}=\mathcal{O}\left(\frac{M_k}{l_n}\right), \quad n \rightarrow \infty,
	\end{align*}
	where $M_K:=\sup_{k\in K}||\mathcal{H}^{-1}k||<\infty$. 
	
	We firstly focus our attention on the denominator $|\mathbb{L} \cap L_n \cap (L_n - \upsilon)|$, and then we will move to the numerator $|(\mathbb{L} \cap L_n \cap (L_n - \upsilon)) \; \Delta \; K(\mathbb{L} \cap L_n \cap (L_n - \upsilon))|$. Under Assumption \ref{lattices}, it holds that
	\begin{equation*}
		|\mathbb{L}\cap L_n\cap (L_n - \upsilon)|=\frac{l_n^d}{\det\left(\mathcal{H}\right)}\left|L_0\cap \left(L_0 - \frac{\upsilon}{l_n}\right)\right| + \mathcal{O}(l_n^{d-1}),  \qquad\forall n\in\N,
	\end{equation*}
	where the left-hand side is the cardinality of the set $\mathbb{L}\cap L_n\cap (L_n - \upsilon)$ while the right-hand side corresponds to the Lebesgue measure of the set $L_0\cap \left(L_0 - \frac{\upsilon}{l_n}\right)$. Indeed, first see that 
	\begin{equation*}
		\begin{split}
			x\in\mathbb{L}\cap L_n\cap (L_n - \upsilon) &\Leftrightarrow x=\mathcal{H} z,z\in\Z^d, \mbox{ and } \mathcal{H} z\in l_n(L_0\cap(L_0-\upsilon/l_n)) \\
			& \Leftrightarrow z\in\Z^d \mbox{ and } z\in  l_n\mathcal{H}^{-1}(L_0\cap(L_0-\upsilon/l_n)),
		\end{split}
	\end{equation*}
	which implies that
	\begin{equation*}
		|\mathcal{H}\Z^d\cap L_n\cap (L_n - \upsilon)|=\#(\Z^d\cap  l_n\mathcal{H}^{-1}(L_0\cap(L_0-\upsilon/l_n))).
	\end{equation*}
	Note that $(\Z^d\cap l_n\mathcal{H}^{-1}(L_0\cap(L_0-\upsilon/l_n))) \setminus (l_n\mathcal{H}^{-1}(L_0\cap(L_0-\upsilon/l_n)))$ is a subset of a fixed-width neighbourhood of the boundary of the set $l_n\mathcal{H}^{-1}(L_0\cap(L_0-\upsilon/l_n))$. Indeed, consider the set 
	\begin{equation*}
		U_{ l_n}:=\bigcup_{k\in\Z^d\cap l_n\mathcal{H}^{-1}(L_0\cap(L_0-\upsilon/l_n))}(k+Q),
	\end{equation*}
	where $Q:=[-1/2,1/2)^d$. Now it is enough to understand the two differences $U_{ l_n} \setminus ( l_n\mathcal{H}^{-1}(L_0\cap(L_0-\upsilon/l_n)))$ and $(l_n\mathcal{H}^{-1}(L_0\cap(L_0-\upsilon/l_n))) \setminus U_{ l_n}$ behave, since $|U_{l_n}|=|\Z^d\cap l_n\mathcal{H}^{-1}(L_0\cap(L_0-\upsilon/l_n))|$ ($U_{l_n}$ is a disjoint union of sets of volume $1$).
	\begin{equation*}
		\begin{split}
			x\in U_{ l_n} & \Rightarrow x=k+q, (k\in\Z^d\cap  (l_n\mathcal{H}^{-1}(L_0\cap(L_0-\upsilon/l_n))))\\
			& \Rightarrow \mbox{dist}(x, l_n\mathcal{H}^{-1}(L_0\cap(L_0-\upsilon/l_n))) \leq ||q||_2 \leq \frac{\sqrt{d}}{2},
		\end{split}
	\end{equation*}
	since $k\in l_n\mathcal{H}^{-1}(L_0\cap(L_0-\upsilon/l_n))$. So this implies that
	\begin{equation*}
		x\in U_{ l_n} \setminus ( l_n\mathcal{H}^{-1}(L_0\cap(L_0-\upsilon/l_n))) \Rightarrow\mbox{dist}(x,\partial( l_n\mathcal{H}^{-1}(L_0\cap(L_0-\upsilon/l_n)))) \leq \frac{\sqrt{d}}{2}.
	\end{equation*}
	Now suppose that $x\in( l_n\mathcal{H}^{-1}(L_0\cap(L_0-\upsilon/l_n))) \setminus U_{ l_n}$. Because of the definition of $U_{ l_n}$, let $k\in\Z^d$ such that the cube $k+Q$ contains $x$. But $x\notin U_{ l_n}\Rightarrow k\notin( l_n\mathcal{H}^{-1}(L_0\cap(L_0-\upsilon/l_n)))$ and so it holds that
	\begin{equation*}
		\begin{split}
			&x\in( l_n\mathcal{H}^{-1}(L_0\cap(L_0-\upsilon/l_n)),k\notin( l_n\mathcal{H}^{-1}(L_0\cap(L_0-\upsilon/l_n))\\
			\Rightarrow& \mbox{dist}(x,\partial( l_n\mathcal{H}^{-1}(L_0\cap(L_0-\upsilon/l_n))) \leq ||x-k||_2 \leq \frac{\sqrt{d}}{2}.
		\end{split}
	\end{equation*}
	Thanks to these two relationships between $U_{ l_n}$ and $l_n\mathcal{H}^{-1}(L_0\cap(L_0-\upsilon/l_n))$, and since since $|U_{l_n}|=|Z^d\cap(l_n\mathcal{H}^{-1}(L_0\cap(L_0-\upsilon/l_n)))|$, it is easy to see that
	\begin{align*}
		& \Big| |U_{l_n}|-|l_n\mathcal{H}^{-1}(L_0\cap(L_0-\upsilon/l_n)|)\Big| \\
		& \leq |U_{l_n}\setminus (l_n\mathcal{H}^{-1}(L_0\cap(L_0-\upsilon/l_n))|+|(l_n\mathcal{H}^{-1}(L_0\cap(L_0-\upsilon/l_n)) \setminus U_{l_n}|\\
		&=|U_{l_n} \Delta (l_n\mathcal{H}^{-1}(L_0\cap(L_0-\upsilon/l_n))| \\
		& \leq |\{x\in\R^d: \mbox{dist}(x,\partial (l_n\mathcal{H}^{-1}(L_0\cap(L_0-\upsilon/l_n))\leq \sqrt{d}/2\}|,
	\end{align*}
	where the last inequality follows from the relationships on $U_{ l_n} \setminus ( l_n\mathcal{H}^{-1}(L_0\cap(L_0-\upsilon/l_n))$ and $( l_n\mathcal{H}^{-1}(L_0\cap(L_0-\upsilon/l_n)) \setminus U_{ l_n}$ (the first inequality holds because if $|A|=|B|$ then $|A\cup(A\setminus B)|=|A|=|B|=|B\cup(B\setminus A)| \Rightarrow |A|-|B|=|A-B|-|B-A|$). Now, Assumption \ref{lattices} implies
	\begin{align*}
		& |\{x\in\R^d: \mbox{dist}(x,\partial (l_n\mathcal{H}^{-1}(L_0\cap(L_0-\upsilon/l_n))\leq \sqrt{d}/2\}|\\
		=& |l_n\{x/l_n\in\R^d: \mbox{dist}(x/l_n,\partial \mathcal{H}^{-1}(L_0\cap(L_0-\upsilon/l_n)\leq \sqrt{d}/(2l_n)\}|\\
		=& l_n^{d}\mathcal{O}(1/l_n)=\mathcal{O}(l_n^{d-1}).
	\end{align*}
	The size of the set $L_n(\cdot,\upsilon)$ can now be computed as follows. $\forall \upsilon \in \mathbb{L}$,
	\begin{equation}
		\label{Folner2}
		\begin{split}
			|L_n(\cdot,\upsilon)|&=|\mathbb{L}\cap L_n\cap (L_n - \upsilon)|\\
			& =|\mathcal{H}\Z^d\cap(L_n\cap(L_n - \upsilon))|\\
			& = \det(\mathcal{H}^{-1}) l_n^d \left|  L_0\cap \left( L_0 - \frac{\upsilon}{l_n} \right) \right| + \mathcal{O}( l_n^{d-1})\\
			&\sim \frac{l_n^d}{\det(\mathcal{H})}|L_0|, \; n\rightarrow\infty.
		\end{split}
	\end{equation}
	
	Assumption \ref{lattices} is also fundamental to study the quantity $|(\mathbb{L} \cap L_n \cap (L_n - \upsilon)) \; \Delta \; K(\mathbb{L} \cap L_n \cap (L_n - \upsilon))|$. Following similar arguments as before, it follows that 
	\begin{equation*}
		\begin{split}
			&x\in(k+(\mathbb{L} \cap L_n \cap (L_n - \upsilon))) \setminus (\mathbb{L} \cap L_n \cap (L_n - \upsilon)) \\
			\Rightarrow & x=k+l, l\in(\mathbb{L} \cap L_n \cap (L_n - \upsilon)), x\notin(\mathbb{L} \cap L_n \cap (L_n - \upsilon))\\
			\Rightarrow & \mbox{dist}(x,\partial(l_n\mathcal{H}^{-1}(L_0 \cap (L_0 - \upsilon/l_n))))\leq||\mathcal{H}^{-1}k||,
		\end{split}
	\end{equation*}
	which implies that
	\begin{equation*}
		\begin{split}
			&(k+(\mathbb{L} \cap L_n \cap (L_n - \upsilon))) \setminus (\mathbb{L} \cap L_n \cap (L_n - \upsilon)) \\
			& \subset \left\{x\in\R^d:\mbox{dist}(x,\partial(l_n\mathcal{H}^{-1}(L_0 \cap (L_0 - \upsilon/l_n))))\leq||\mathcal{H}^{-1}k|| \right\}.
		\end{split}
	\end{equation*}
	Moreover, 
	\begin{align*}
		& (\mathbb{L} \cap L_n \cap (L_n - \upsilon)) \setminus (k+(\mathbb{L} \cap L_n) \cap (L_n - \upsilon)) \\
		&\subset \left\{x \in \R^d: \mbox{dist} (x, \partial(l_n\mathcal{H}^{-1}L_0 \cap l_n\mathcal{H}^{-1}(L_0 - \cap (L_0 - \upsilon/l_n) ))) \leq ||\mathcal{H}^{-1}k|| \right\}\\    
		\Rightarrow & (\mathbb{L} \cap L_n \cap (L_n - \upsilon)) \setminus (k+(\mathbb{L} \cap L_n \cap (L_n - \upsilon))) \\
		&\subset l_n\left\{x/l_n\in\R^d:\mbox{dist} ( x/l_n, \partial \mathcal{H}^{-1} (L_0 \cap (L_0 - \upsilon/l_n)) )\leq ||\mathcal{H}^{-1}k||/l_n \right\}\\
		\Rightarrow & |(\mathbb{L} \cap L_n \cap (L_n - \upsilon)) \setminus (k+(\mathbb{L} \cap L_n\cap (L_n - \upsilon)))|=\mathcal{O}(||\mathcal{H}^{-1}k||l_n^{d-1}), \quad n \rightarrow \infty,
	\end{align*}
	for all $k\in K$. Since $K$ is compact, it holds that
	\begin{equation}
		\label{Folner1}
		\begin{split}
			&|(\mathbb{L} \cap L_n \cap (L_n - \upsilon)) \; \Delta \; K(\mathbb{L} \cap L_n \cap (L_n - \upsilon))|\\
			& \leq l^d_n \Big|\left\{x/l_n\in\R^d:\mbox{dist}\left(x/l_n, \partial(\mathcal{H}^{-1} (L_0 \cap (L_0 - \upsilon/l_n)))\right)\leq M_K/l_n \right\}\Big|.
		\end{split}
	\end{equation}
	Relationships \eqref{Folner1} and \eqref{Folner2} implies that $\mathbb{L}\cap L_n\cap (L_n - \upsilon)$ is a F\o lner sequence.
	\begin{flushright}
		$\square$
	\end{flushright}
\end{proof}

\begin{Lemma}
	\label{tempered}
	\upshape
	Under Asumption \eqref{lattices}, the sequence of $\mathbb{L} \cap L_n \cap (L_n - \upsilon)$ is a tempered F\o lner sequence. 
\end{Lemma}
\begin{proof}
	Indeed for all $k\geq 1$ it holds that 
	\begin{equation*}
		(\mathbb{L} \cap L_k \cap (L_k - \upsilon))^{-1}(\mathbb{L} \cap L_n \cap (L_n - \upsilon))=-(\mathbb{L} \cap L_k \cap (L_k - \upsilon))+(\mathbb{L} \cap L_n \cap (L_n - \upsilon)), 
	\end{equation*}
	and  since $\{l_n\}_{n\geq 1}$ is increasing, 
	\begin{equation*}
		\begin{split}
			& -(\mathbb{L} \cap L_k \cap (L_k - \upsilon))+(\mathbb{L} \cap L_n \cap (L_n - \upsilon))\\
			& \subset -(\mathbb{L} \cap L_n \cap (L_n - \upsilon))+(\mathbb{L} \cap L_n \cap (L_n - \upsilon)) \subset l_n(\mathbb{Z}^d \cap (\mathcal{H}^{-1}(L_0-L_0)))
		\end{split}
	\end{equation*}
	Since $L_0\subset[-1/2,1/2)^d$, and so $L_0-L_0\subset[-1,1)^d$, thanks from Assumption \ref{lattices}
	\begin{equation*}
		\left| \bigcup_{k<n}(\mathbb{L} \cap L_k \cap (L_k - \upsilon))^{-1}(\mathbb{L} \cap L_n  \cap (L_n - \upsilon)) \right|\leq C_1l_n^d|L_0-L_0|,
	\end{equation*}
	with $C_1>0$ positive constant. From \eqref{Folner2}, it holds that 
	\begin{equation*}
		|\mathbb{L} \cap L_n \cap (L_n - \upsilon)| \leq C_2l_n^d|L_0|,
	\end{equation*}
	with $C_2>0$ positive constant.
	\begin{align*}
		\frac{\left| \bigcup_{k<n}(\mathbb{L} \cap L_k \cap (L_k - \upsilon))^{-1}(\mathbb{L} \cap L_n \cap (L_n - \upsilon)) \right|}{|\mathbb{L} \cap L_n \cap (L_n - \upsilon)|} \leq \frac{C_1|L_0-L_0|}{C_2|L_0|}, \quad \forall n\geq 1.
	\end{align*}
	\begin{flushright}
		$\square$
	\end{flushright}
\end{proof}

Please note that under Assumption \eqref{latticet}, the sequence of $\mathbb{T} \cap T_n \cap (T_n - \tau)$ is a tempered F\o lner sequence, by the same arguments as in Lemma \ref{Folner} and Lemma \ref{tempered}. 

Now, the temporal and spatial sampling regions are defined, respectively, as $(\mathbb{T}\cap T_n \cap (T_n-\tau))\times (\mathbb{L}\cap L_n)$ and  $(\mathbb{T}\cap T_n) \times (\mathbb{L} \cap L_n \cap (L_n - \upsilon))$, for all $n\in\N$, $\tau\in\R$ and $\upsilon\in\R^d$ fixed, and the spatio-temporal sampling sites are $(\mathbb{T}\cap T_n\cap (T_n - \tau))\times(\mathbb{L}\cap L_n \cap (L_n - \upsilon))$.

\begin{Lemma}
	\upshape
	Under Assumptions \ref{lattices}, $(\mathbb{T} \cap T_n) \times (\mathbb{L} \cap L_n \cap (L_n - \upsilon))$ is a tempered F\o lner sequence of sets.
\end{Lemma}
\begin{proof}
	Please note that the following inclusion holds
	\begin{equation*}
		(A\times B)\triangle(A^{\prime}\times B^{\prime}) \subset ((A\triangle A^\prime)\times(B\cup B^\prime))\cup((A\cup A^\prime)\times(B\triangle B^\prime))
	\end{equation*}
	Indeed, it is a Følner sequence because, for all $(k_t,k_s)\in\mathbb{T}\times\mathbb{L}$, we have
	\begin{equation*}
		\begin{split}
			&\left| \left( (\mathbb{T}\cap T_n + k_t)\times(\mathbb{L}\cap L_n \cap (L_n - \upsilon) + k_s) \right. \right.\\
			&\qquad\left.\left. \setminus (\mathbb{T}\cap T_n) \times (\mathbb{L}\cap L_n \cap (L_n - \upsilon)) \right) \right.\\
			&\quad\left. \cup \left( (\mathbb{T}\cap T_n) \times (\mathbb{L}\cap L_n \cap (L_n - \upsilon)) \right. \right.\\
			&\qquad\left.\left. \setminus (\mathbb{T}\cap T_n + k_t)\times(\mathbb{L}\cap L_n \cap (L_n - \upsilon)+ k_s) \right) \right|\\
			&\leq \left|(\mathbb{T}\cap T_n + k_t)\setminus(\mathbb{T}\cap T_n)\right|\left|\mathbb{L}\cap L_n\cap(L_n-\upsilon)+k_s\right|\\
			&\quad + \left|\mathbb{T}\cap T_n+k_t\right|\left|(\mathbb{L}\cap L_n\cap(L_n-\upsilon)+k_s)\setminus(\mathbb{L}\cap L_n\cap(L_n-\upsilon))\right|\\
			&\quad + \left|(\mathbb{T}\cap T_n)\setminus(\mathbb{T}\cap T_n+k_t)\right|\left|\mathbb{L}\cap L_n\cap(L_n-\upsilon)\right|\\
			&\quad + \left|\mathbb{T}\cap T_n\right| \left|(\mathbb{L}\cap L_n\cap(L_n-\upsilon))\setminus(\mathbb{L}\cap L_n\cap(L_n-\upsilon)+k_s)\right|.
		\end{split}
	\end{equation*}
	Since translations preserve cardinality, it follows that
	\begin{equation*}
		\begin{split}
			&\frac{\left| \left((\mathbb{T}\cap T_n+k_t)\times (\mathbb{L}\cap L_n\cap(L_n-\upsilon)+k_s)\triangle\left((\mathbb{T}\cap T_n)\times(\mathbb{L}\cap L_n\cap(L_n-\upsilon))\right)\right| \right.}{|\mathbb{T}\cap T_n|,|\mathbb{L}\cap L_n\cap(L_n-\upsilon)|}\\
			&\leq2\frac{|(\mathbb{T}\cap T_n+k_t)\triangle(\mathbb{T}\cap T_n)|}{|\mathbb{T}\cap T_n|}\\
			&\quad+2\frac{|(\mathbb{L}\cap L_n\cap(L_n-\upsilon)+k_s)\triangle(\mathbb{L}\cap L_n\cap(L_n-\upsilon))|}{|\mathbb{L}\cap L_n\cap(L_n-\upsilon)|}.
		\end{split}
	\end{equation*}
	The Følner property follows from Assumption \ref{lattices}, which implies that
	\begin{equation*}
		\begin{split}
			&\frac{|(\mathbb{T}\cap T_n+k_t)\triangle(\mathbb{T}\cap T_n)|}{|\mathbb{T}\cap T_n|}\longrightarrow 0,\\
			&\frac{|(\mathbb{L}\cap L_n\cap(L_n-\upsilon)+k_s)\triangle(\mathbb{L}\cap L_n\cap(L_n-\upsilon))|}{|\mathbb{L}\cap L_n\cap(L_n-\upsilon)|}\longrightarrow 0,
		\end{split}
	\end{equation*}
	as $n\rightarrow\infty$. The sequence $(\mathbb{T}\cap T_n)\times(\mathbb{L}\cap L_n \cap (L_n - \upsilon))$ is also a tempered because
	\begin{align*}
		&\bigcup_{k<n}((\mathbb{T}\cap T_k)\times(\mathbb{L}\cap L_k \cap (L_k- \upsilon)))^{-1} ((\mathbb{T}\cap T_n)\times(\mathbb{L}\cap L_n \cap (L_n - \upsilon)))\\
		&\subset \left(\bigcup_{k<n}(\mathbb{T}\cap T_k)^{-1}(\mathbb{T}\cap T_n)\right) \times \left(\bigcup_{k<n}(\mathbb{L}\cap L_k \cap (L_k - \upsilon))^{-1}(\mathbb{L}\cap L_n \cap (L_n - \upsilon))\right)\\
		\Rightarrow & \left| \bigcup_{k<n}((\mathbb{T}\cap T_k)\times(\mathbb{L}\cap L_k \cap (L_k - \upsilon)))^{-1}((\mathbb{T}\cap T_n)\times(\mathbb{L}\cap L_n \cap (L_n - \upsilon))) \right|\\
		&\leq \frac{C_t|T_0-T_0|}{|T_0|} \frac{C_s|L_0-L_0|}{|L_0|}, \quad \forall n\geq 1,
	\end{align*}
	with $C_t$, $C_s$ positive constants.
	\begin{flushright}
		$\square$
	\end{flushright}
\end{proof}

\begin{Lemma}
	\upshape
	Under Assumptions \ref{latticet}, $(\mathbb{T}\cap T_n \cap (T_n-\tau))\times (\mathbb{L}\cap L_n)$ is a tempered F\o lner sequence of sets.
\end{Lemma}
\begin{proof}
	Same as the previous Lemma.
\end{proof}

\section*{Supplementary material: additional proofs}
\label{sec:C}

\noindent\textbf{Proof of Proposition \ref{inheritancee:X}}
Since $\sqrt{x+y}\leq\sqrt{x}+\sqrt{y}$ for all $x,y\geq 0$, it holds that
\begin{equation*}
	\begin{split}
		& \mathbb{E}\left[ \norm{\textbf{X}_t(x)-\mathbb{E}[\textbf{X}_t(x)]}^{2+\eta} \right] \\
		& = \mathbb{E}\Bigg[ \Bigg( \sum_{i=1}^k \Big( (\textbf{Z}_{t+\tau_i}(x)-\textbf{Z}_t(x))^2 + (\textbf{Z}_t(x+\upsilon_i)-\textbf{Z}_t(x))^2 \\
		& \qquad\qquad -\mathbb{E}[(\textbf{Z}_{t+\tau_i}(x)-\textbf{Z}_t(x))^2]-\mathbb{E}[(\textbf{Z}_t(x+\upsilon_i)-\textbf{Z}_t(x))^2] \Big)^2 \Bigg)^{\frac{2+\eta}{2}} \Bigg]\\
		& \leq \mathbb{E}\Bigg[ \Bigg( \sum_{i=1}^k \Big( \textbf{Z}_{t+\tau_i}(x)-\textbf{Z}_t(x))^2 + \textbf{Z}_t(x+\upsilon_i)-\textbf{Z}_t(x))^2 \\
		& \qquad\qquad -\mathbb{E}[(\textbf{Z}_{t+\tau_i}(x)-\textbf{Z}_t(x))^2] -\mathbb{E}[(\textbf{Z}_t(x+\upsilon_i)-\textbf{Z}_t(x))^2] \Big) \Bigg)^{2+\eta} \Bigg] <\infty,
	\end{split}
\end{equation*}
where the last inequality holds by using Proposition 3.6 of \citep{CSS20} to prove $\mathbb{E}\left[ |\textbf{Z}_t(x)|^{2} \right]<\infty$, $\mathbb{E}\left[ |\textbf{Z}_t(x)|^{2+\eta} \right]<\infty$ and $\mathbb{E}\left[ |\textbf{Z}_t(x)|^{4+2\eta} \right]<\infty$. 

Following Proposition 3.12 of \citep{CSS20}, used for the first inequality of the thesis, it holds that
\begin{equation*}
	\begin{split}
		&A_{\tau_i}(0) \cap  V_{(\tau_i,0)}^{\psi}  \subseteq  A_0(0) \cap V_0^{\psi-|\tau_i|},\\
		&A_0(\tau_i,\upsilon_i) \cap  V_{(0,\upsilon_i)}^{\psi}  \subseteq  A_0(0) \cap V_0^{\psi-\norm{\upsilon_i}_{\infty}},\\
	\end{split}
\end{equation*}
for all $i\in\{1, \dots, k\}$. Now, 
\begin{equation*}
	\begin{split}
		\theta_Y(r)\leq&2\left( 
		Var(\Lambda^{\prime}) \int_H\int_{A_0(0)\cap V_0^{\psi}} f(A,t-s,x-\xi)^2\,d\xi ds \pi(dA)\right.\\
		&+Var(\Lambda^{\prime})\int_H\int_{A_0(0)\cap V_0^{\psi}} f(A,t+\tau_1-s,x-\xi)^2\,d\xi ds \pi(dA)\\
		&+\dots\\
		&+Var(\Lambda^{\prime})\left.\int_H\int_{A_0(0)\cap V_0^{\psi}} f(A,t+\tau_k-s,x-\xi)^2\,d\xi ds \pi(dA)\right.\\
		&+Var(\Lambda^{\prime})\int_H\int_{A_0(0)\cap V_0^{\psi}} f(A,t-s,x+\upsilon_1-\xi)^2\,d\xi ds \pi(dA)\\
		&+\dots\\
		&+Var(\Lambda^{\prime})\left.\int_H\int_{A_0(0)\cap V_0^{\psi}} f(A,t-s,x+\upsilon_k-\xi)^2\,d\xi ds \pi(dA)\right)^{\frac{1}{2}}\\
		&\leq2\sqrt{2k+1}\left( Var(\Lambda^{\prime}) \int_H\int_{A_0(0)\cap V_0^{\psi-M}} f(A,t-s,x-\xi)^2\,d\xi ds \pi(dA)\right)^{\frac{1}{2}}
	\end{split}
\end{equation*}

The second inequality of the thesis follows from Proposition 2.4 of \citep{CSS20} for the random fields $\textbf{Y}$, and it is necessary to prove that $\mathbb{E}[\norm{\textbf{Z}_0(0)}^p]$ is bounded for $p>2$, which holds under the hypothesis, and that the function 
\begin{equation*}
	\begin{split}
		&\hslash: \R^{1+2k} \longrightarrow \R^{k},\\
		&(x_0,\dots,x_{2k}) \longmapsto((x_1-x_0)^2+(x_{k+1}-x_0)^2, \dots,(x_k-x_0)^2+(x_{2k}-x_0)^2)
	\end{split}
\end{equation*}
and such that $\hslash(0)=0$ and 
\begin{equation*}
	\norm{\hslash(x)-\hslash(y)}\leq C_\hslash \norm{x-y}(1+\norm{x}+\norm{y}),
\end{equation*}
for $x,y\in\R^{1+2k}$ and $C_\hslash>0$. Define the following functions
\begin{align*}
	& \pi_p:\R^{1+2k}\longrightarrow\R^{1+2k},(x_0,\dots,x_{2k})\longmapsto(x_0^2,\dots,x_{2k}^2),\\
	& \pi_q:\R^{1+2k}\longrightarrow\R^{2k},(x_0,\dots,x_{2k})\longmapsto(x_1x_0,\dots,x_{2k}x_0),\\
	& \pi_0:\R^{1+2k}\longrightarrow\R,(x_0,\dots,x_{2k})\longmapsto x_0,\\
	& \pi_1:\R^{1+2k}\longrightarrow\R^k,(x_0,\dots,x_{2k})\longmapsto (x_1,\dots,x_{2k}).
\end{align*}
Since the projections $\pi_0$ and $\pi_1$ are Lipschitz functions with Lipschitz constant equal to 1, the following calculations can be performed.
\begin{align*}
	& \norm{\hslash(x)-\hslash(y)}_1 \\
	& = \sum_{i=1}^k|(x_i-x_0)^2-(y_i-y_0)^2+(x_{k+i}-x_0)^2-(y_{k+i}-y_0)^2|\\
	& \leq\sum_{i=1}^k|x_i^2-y_i^2|+|x_0^2-y_0^2|+|x_ix_0-y_iy_0| + |x_{k+i}^2-y_{k+i}^2|+|x_0^2-y_0^2|+|x_{k+i}x_0-y_{k+i}y_0|\\
	& = \norm{\pi_1(\pi_p(x))-\pi_1(\pi_p(y))}_1 + 2\norm{\pi_0(\pi_p(x))-\pi_0(\pi_p(y))}_1 + \norm{\pi_q(x)-\pi_q(y)}_1\\
	& \leq 3\norm{\pi_p(x)-\pi_p(y)}_1 + \norm{\pi_q(x)-\pi_q(y)}_1\\
	& \leq 4\norm{x-y}_1(1+\norm{x}_1+\norm{y}_1),
\end{align*}
for all $x,y\in\R^{1+2k}$. The last inequality holds since $\pi_p$ and $\pi_q$ are locally Lipschitz continuous functions with Lipschitz constants equal to $C_{\pi_p}$ and $C_{\pi_q}$, respectively, so it is possible to apply Proposition 2.4 of \citep{CSS20} to both of them. The norm $\norm{\cdot}_1$ has been considered since all the norms in $\R^n$ are equivalent.
The well-posedness of the random field $\textbf{X}$ follows in the same way by using the same results.

The relationship on $\theta_{\textbf{X}} (r)$ follows from applying firstly Proposition 3.12 of \citep{CSS20} and then Proposition 2.4 of \citep{CSS20} to connect the the $\theta_{lex}$ weak coefficient of $\textbf{Z}$ to the ones of $\textbf{X}$.
\begin{flushright}
	$\square$
\end{flushright}

\noindent\textbf{Proof of Theorem \ref{consitency}}
Let $\xi_0\in\Xi$ be the true parameter of the spatial variogram model of the MMAF $\textbf{Z}$. The thesis follows immediately by applying Theorem 3.1 of \citep{LS}, since it is sufficient to demonstrate that $2\hat{\gamma}_n(\tau_i,\upsilon_i) - 2\gamma(\tau_i,\upsilon_i;\xi_0) \overset{a.s}{\rightarrow} 0$ as $n \rightarrow \infty$ for $i=1, \dots, k$. This result follows by applying Theorem 1.2 of \citep{LINDESTRAUSS01}.

Let's consider the following random field
\begin{equation*}
	\textbf{W}_{\tau,\upsilon}(t,x)=(\textbf{Z}_{t+\tau}(x)-\textbf{Z}_t(x))^2+(\textbf{Z}_{t}(x+\upsilon)-\textbf{Z}_t(x))^2, \; \forall (\tau,\upsilon)\in\mathbb{T}\times\mathbb{L}
\end{equation*}
and define the amenable group $(G,+)=(\Z^{1+d})$ (see \citep{LINDESTRAUSS01} for its definition) which acts on $(\Omega,\mathcal{F},\mathbb{P})$ trough translation of the underlying random field $\textbf{Z}$ of elements in $\mathbb{T}\times\mathbb{L}$. Please note that, thanks to Theorem 3.6 of \citep{PV19}, $\textbf{Z}$ is mixing and so $\textbf{W}$ is, since it is a measurable transformation of the latter. This implies that the random field $\textbf{W}$ is also ergodic on a discrete subset of spatio-temporal translations, such as $\mathbb{T}\times\mathbb{L}$.

Recalling the notation used in \eqref{empvariost}, for all $\tau_i\in\{\tau_1,...,\tau_k\}$, $\upsilon_i\in\{\upsilon_1,...,\upsilon_k\}$ in the estimator \eqref{empWLSE}, it holds
\begin{align*}
	2\hat{\gamma}_n(\tau_i,\upsilon_i) &:= \frac{1}{|L_n|} \sum_{x_j\in L_n} \frac{1}{|T_n(\tau,x_j)|} \sum_{(t_i,x_j) \in T_n(\tau,x_j)} \left(\textbf{Z}_{t_i+\tau}(x_j)-\textbf{Z}_{t_i}(x_j)\right)^2\\
	& + \frac{1}{|T_n|} \sum_{t_i\in T_n} \frac{1}{|L_n(t_i,\upsilon)|} \sum_{(t_i,x_j) \in L_n(t_i,\upsilon)} \left(\textbf{Z}_{t_i}(x_j+\upsilon)-\textbf{Z}_{t_i}(x_j)\right)^2\\
	&\overset{a.s}{\rightarrow} Var \left( ((\textbf{Z}_{t_i+\tau}(x ) - \textbf{Z}_t(x))^2 \right)+Var \left( ((\textbf{Z}_t(x + \upsilon_i) - \textbf{Z}_t(x))^2 \right), n\rightarrow\infty,
\end{align*}
where the converges result follows by Theorem 1.2 of \citep{LINDESTRAUSS01}, which holds if the assumptions \ref{latticet} and \ref{latticet} hold for all $\tau_i\in\{\tau_1,...,\tau_k\}$, $\upsilon_i\in\{\upsilon_1,...,\upsilon_k\}$, respectively. Note that, thanks to the strict stationarity of the underlying MMAF, it follows
\begin{equation*}
	2\hat{\gamma}_n(\upsilon) \overset{a.s}{\rightarrow} Var \left( ((\textbf{Z}_{\tau}( 0) - \textbf{Z}_0(0))^2 \right) + Var \left( ((\textbf{Z}_0( \upsilon) - \textbf{Z}_0(0))^2 \right) 
\end{equation*}
\begin{flushright}
	$\square$
\end{flushright}

\noindent\textbf{Proof of Theorem \ref{CLT}}
The asymptotic limit in distribution result \eqref{asymptotitc} follows directly from Theorem 3.2 of \citep{LS} because, under the assumptions, Theorem 3.13 of \citep{CSS20} applies. Indeed $\mathbb{E}\left[|Z_0(0)^{4+2\eta}|\right]<\infty$ holds because of Proposition 3.6 of \citep{CSS20}, and it implies that the random field $\textbf{X}_t(x)-\mathbb{E}[\textbf{X}_t(x)]$ has  finite moments of order $2+\eta$. Moreover, it is centred and strictly stationary because $\textbf{Z}$ is strictly stationary and ergodic, since it is a measurable transformation of $\textbf{Z}$, which is ergodic (Proposition 4.3 of \citep{K85}). Furthermore, the random field $\textbf{X}_t(x)-\mathbb{E}[\textbf{X}_t(x)]$ is $\theta$-leax weakly dependent by Proposition \ref{inheritancee:X}.
\begin{flushright}
	$\square$
\end{flushright}

\subsection*{Proofs of Sect. \ref{sec:3.1}}
\label{sec:C.1}

\begin{Lemma}
	\label{Lemma1_2d}
	\upshape
	Let $\textbf{Z}=(\textbf{Z}_t(x))_{(t,x)\in\R\times\R}$ be an STOU or MSTOU with $\Lambda^\prime$ having zero mean and finite second moments, let $\{ \tau_1, \dots, \tau_k\}\subset\R$ and $\{ \upsilon_1, \dots, \upsilon_k\}\subset\R^q$ be a finite set of temporal and spatial lags, and let $2\gamma(\tau,\upsilon;\xi)$ be the STOU or MSTOU sum of the temporal and variogram models, respectively defined by \eqref{STOU1dvar} and \eqref{MSTOU1dvar}. Then the following conditions hold for both the models.
	\begin{enumerate}[label=(C.\arabic*)]
		\item[$(C.1)$]
		For any $\epsilon >0$, there exists a $\delta >0$ such that 
		\begin{equation*}
			\inf\left\{ \sum_{i=1}^k (2\gamma(\tau_i,\upsilon_i;\xi_1) - 2\gamma(\tau_i,\upsilon_i;\xi_2))^2 : ||\xi_1-\xi_2||\geq \epsilon \right\} > \delta.
		\end{equation*}
		\item[$(C.2)$]
		\begin{enumerate}[label=(\roman*)]
			\item $\sup\{ 2\gamma(\tau,\upsilon;\xi) : (\tau,\upsilon)\in\R^2,\xi\in\Xi \}<\infty$.
			\item[\hspace{2.8em}(ii)] $2\gamma(\tau,\upsilon;\xi)$ has continuous partial derivatives respect to $\xi$ of order $1$. 
		\end{enumerate}
	\end{enumerate}
\end{Lemma}
\begin{proof}
	Please note that $(C.1)$ implies the following condition.
	\begin{enumerate}[label=(C.\arabic*)]
		\item[$(C.1)^{\prime}$]
		\begin{equation*}
			\sum_{i=1}^k (2\gamma(\tau_i,\upsilon_i;\xi_1)-2\gamma(\tau_i,\upsilon_i;\xi_2))^2>0,
		\end{equation*}
	\end{enumerate}
	for all $\xi_1\neq\xi_2\in\Xi$. Moreover, $(C.1)^{\prime}$ plus the continuity of $2\gamma(\tau,\upsilon;\xi)$ and the hypothesis that $\Xi$ is a compact set, imply $(C.1)$ and $(C.2)(i)$. So it remains to show $(C.1)^{\prime}$ and $(C.2)(ii)$ for both STOU and MSTOU.
	
	Let's start from the STOU model and condition $(C.1)^{\prime}$. In order to prove it, it is necessary to study when $\sum_{i=1}^k (2\gamma(\tau_i\upsilon_i;\xi_1) - 2\gamma(\tau_i\upsilon_i;\xi_1))^2=0$ for all $\xi_1\neq\xi_2$ in $\Xi$. Letting $\xi=(A,c,Var(\Lambda^{\prime})) \in\Xi\subset\R_+^3$, then it holds
	\begin{equation*}
		\begin{aligned}
			& \sum_{i=1}^k (2\gamma(\tau_i\upsilon_i;\xi_1) - 2\gamma(\tau_i\upsilon_i;\xi_1))^2 = 0, & \forall \xi_1\neq\xi_2\\
			& \Leftrightarrow 2\gamma(\tau_i\upsilon_i;\xi_1) = 2\gamma(\tau_i\upsilon_i;\xi_1), & \forall i=1,\dots k, \; \forall \xi_1\neq\xi_2\\
			& \Leftrightarrow Var(\Lambda^{\prime})_1\frac{c_1}{A_1^2} \left(2 - \exp\left\{ -A_1|\tau_i| \right\} - \exp\left\{ -\frac{A_1}{c_1}|\upsilon_i| \right\} \right) &\\
			& \quad = Var(\Lambda^{\prime})_2\frac{c_2}{A_2^2} \left(2 - \exp\left\{ -A_2|\tau_i| \right\} - \exp\left\{ -\frac{A_2}{c_2}|\upsilon_i| \right\} \right) & \forall i=1,\dots k, \; \forall \xi_1\neq\xi_2
		\end{aligned}
	\end{equation*}
	
	Note that we have three equations involving three parameters, and so the sum of the temporal and spatial variogram produces an injective function on the parameter space $\Xi$. Condition (C.2)(ii) is also satisfied, given the continuity of its partial derivatives on $\Xi$, which is a compact set from Assumption \ref{asymptotic:parameters} (the STOU theoretical model is continuous on $\Xi$).
	
	The subsequent discussion concerns the MSTOU random field. The initial step is to establish condition $(C.1^{\prime})$. In order to address the issue under discussion, the same argument as for the STOU random field is employed. Letting $\xi=(\alpha,\beta,c,Var(\Lambda^{\prime})) \in(2,\infty) \times\R_+^3$, then it holds
	\begin{equation*}
		\begin{aligned}
			& \sum_{i=1}^k (2\gamma(\tau_i,\upsilon_i;\xi_1) - 2\gamma(\tau_i,\upsilon_i;\xi_1))^2=0, & \forall \xi_1\neq\xi_2 \\
			& \Leftrightarrow 2\gamma(\tau_i,\upsilon_i;\xi_1)=2\gamma(\tau_i,\upsilon_i;\xi_2), & \forall i=1,\dots k, \; \forall \xi_1\neq\xi_2\\
		\end{aligned}
	\end{equation*}
	Note that, for the same arguments of the STOU, we have four equations involving four parameters, and so the sum of the temporal and spatial variogram produces an injective function on the parameter space $\Xi$. Moreover, in this case, the MSTOU spatial variogram has continuous partial derivatives on $\Xi \subset (2,\infty) \times \R_+^3$, which is a compact set from Assumption \ref{asymptotic:parameters}.
	\begin{flushright}
		$\Box$
	\end{flushright}
\end{proof}

\begin{Lemma}
	\label{Lemma2_2d}
	\upshape
	Let $2\gamma(\tau,\upsilon;\xi)$ be the sum of the STOU temporal and spatial variograms defined in \eqref{STOU1dvar}, where $\xi\in\Xi\subset\R_+^3$. Let $\xi_0:=(A_0,c_0, Var(\Lambda^{\prime})_0)\in\Xi\subset\R_+^3$ be the exact value of the parameter vector of $2\gamma(\tau,\upsilon;\xi)$. Let $\Gamma(\xi_0)$ be the matrix with columns equal to the derivatives of $2\gamma(\tau,\upsilon;\xi)$ with respect the parameters calculated on the $k$ lags $\{(\tau_1,\upsilon_1), \dots, (\tau_k,\upsilon_k)\}\subset\R^2$. If $k\geq3$, then the matrix $\Gamma(\xi_0)$ has rank 3. 
	
	Let $2\gamma(\tau,\upsilon;\xi)$ be the sum of the MSTOU temporal and spatial variograms defined in \eqref{MSTOU1dvar}, where $\xi\in\Xi\subset(2,\infty)\times\R^3_+$. Let $\xi_0 := (\alpha_0, \beta_0, c_0, Var(\Lambda^{\prime})_0) \in\Xi\subset (2,\infty)\times\R^3_+$ be the exact value of $2\gamma(\tau,\upsilon;\xi)$. If $k\geq 4$, then the matrix $\Gamma(\xi_0)$ has rank 4.
\end{Lemma}
\begin{proof}
	It follows from Assumption \ref{asymptotic:parameters} and from the expressions of the temporal and spatial variograms; see \eqref{STOU1dvar} and \eqref{MSTOU1dvar}.
	\begin{flushright}
		$\Box$
	\end{flushright}
\end{proof}

\begin{Lemma}
	\label{Lemma3_3d_2d}
	\upshape
	Let $\textbf{X}$ defined in \eqref{def:X}, with $\textbf{Z}$ be either the STOU \eqref{def:stou} or MSTOU \eqref{def:mstou}, and let $(\gamma,\sigma^2,\nu,\pi)$ its characteristic quadruplet. If $\Lambda^\prime$ has zero mean and finite moments of order $4+2\eta$ with $\eta>0$, it holds that $\mathbb{E}\left[ |Z_t(x)|^{2+\eta} \right]<\infty$ and $\mathbb{E}\left[ ||X_t(x)||^{2+\eta} \right]<\infty$.
\end{Lemma}
\begin{proof}
	This result follows from Proposition \ref{inheritancee:X} and Proposition 3.6 of \citep{CSS20}. Let $r\in[2,\infty)$, then it holds that $f\in L^r(\R^2,dtdx)$.
	\begin{equation*}
		\begin{split}			
			\int_{A_t(x)} \left(e^{-A(t-s)}\right)^r \, d\xi ds & = 2c e^{-Art} \int_{-\infty}^t e^{Ars}s \, ds \\
			& = 2c e^{-Art} \left( \frac{s e^{Ars}}{Ar}\Bigg|_{-\infty}^t - \frac{2}{(Ar)^2}  e^{Ars}\Bigg|_{-\infty}^t \right)<\infty.
		\end{split}
	\end{equation*}
	Note that $f\in L^r((0,\infty)\times\R^2,\pi\otimes dtdx)$ holds also for the MSTOU. Indeed, it is possible to perform the following calculations.
	\begin{equation*}
		\begin{split}
			& \int_0^{\infty} \int_{A_t(x)} \left( e^{-A(t-s)} \right)^r \frac{\beta^{\alpha}}{\Gamma(\alpha)}A^{\alpha-1}e^{-\beta A} \, d\xi ds dA \\
			& = \int_0^{\infty} 2c \left( \frac{t}{Ar} - \frac{2}{(Ar)^2} \right) \frac{\beta^{\alpha}}{\Gamma(\alpha)}A^{\alpha-1}e^{-\beta A} \, dA \\
			& = \frac{2c\beta}{r\Gamma(\alpha-1)}\left( t-\frac{2\beta}{r\Gamma(\alpha-2)} \right) < \infty
		\end{split}
	\end{equation*}
	The thesis follows by applying \ref{inheritancee:X}
	\begin{flushright}
		$\Box$
	\end{flushright}
\end{proof}

\begin{Lemma}
	\label{Lemma4_2d}
	\upshape
	Let $\textbf{X}$ be a random field defined in \eqref{def:X}, where $Z_t(x)$ is either the STOU \eqref{def:stou} or MSTOU \eqref{def:stou} with $\Lambda^\prime$ having zero-mean and finite moments of order $4+2\eta$, with $\eta>0$. Then, for the STOU random field, it holds that 
	\begin{equation*}
		\theta_{X_t(x)- \mathbb{E}\left[ X_t(x) \right]}(r))\in\mathcal{O}(r^{-u}),
	\end{equation*}
	for all $u>2\left(1+\frac{1}{\eta}\right)$. Regarding the MSTOU, if in addition $\alpha-2>4\left(1+\frac{1}{\eta}\right)^2$, then 
	\begin{equation*}
		\theta_{X_t(x)- \mathbb{E}\left[ X_t(x) \right]}(r))\in\mathcal{O}(r^{-u}),
	\end{equation*}
	for all $u>2\left(1+\frac{1}{\eta}\right)$.
\end{Lemma}
\begin{proof}
	It follows from Proposition \ref{inheritancee:X}, Proposition 3.6 and Theorem 3.29/3.30 of \citep{CSS20}.
	\begin{flushright}
		$\Box$
	\end{flushright}
\end{proof}

\noindent\textbf{Proof of Corollary \ref{CLT1d}} The demonstration of the hypothesis of Theorem \ref{CLT} follows from Lemma \ref{Lemma1_2d} - Lemma \ref{Lemma4_2d}, using Theorem 3.13 of \citep{CSS20} for the asymptotic distribution of the variogram (the condition on the rank of $\Gamma(\xi_0)$ is satisfied thanks to Lemma \ref{Lemma2_2d}). The random field  $X_t(x) - \mathbb{E}\left[ X_t(x) \right]$ is centered and ergodic, thanks to Theorem 3.6 of \citep{PV19} Proposition 4.3 of \citep{K85}. Moreover, thanks to Lemma \ref{Lemma3_3d_2d}, and $\theta_{X_t(x)- \mathbb{E}\left[ X_t(x) \right]}(r))\in\mathcal{O}(r^{-u})$ with $u>2\left(1+\frac{1}{\eta}\right)$ follows form Lemma \ref{Lemma4_2d}.
\begin{flushright}
	$\Box$
\end{flushright}

\subsection*{Proofs of Sect. \ref{sec:3.2}}
\label{sec:C.2}
This section provides a detailed presentation of the proofs for Theorem \ref{consistency3d}, Theorem \ref{asymptotic3d} and Corollary \ref{CLT2dtrue}. The same Lemmas as in Supplementary material \ref{sec:C.1} are presented, but for the $d=2$ case.

\noindent\textbf{Proof of Theorem \ref{consistency3d}} The thesis follows by using Theorem \eqref{consitency} and applying the a.s. convergence of the argmin of weighted least squares errors from Theorem 2.1 of \citep{NMcF94}, using the same arguments as in Theorem 3.1 of \citep{LS}.
\begin{flushright}
	$\Box$
\end{flushright}

\noindent\textbf{Proof of Theorem \ref{asymptotic3d}} We cannot use the same arguments as Theorem 3.2 of \citep{LS}, since in this case the residual therm $g^*_n(\xi)=g_n(\xi)+b(\xi_0,\xi)$, where $b(\xi_0,\xi):=(2\gamma(\tau_1,\upsilon_1;\xi_0) - 2\gamma^*(\tau_1,\upsilon_1;\xi),$ $\dots$ $,2\gamma(\tau_k,\upsilon_k;\xi_0) - 2\gamma^*(\tau_k,\upsilon_k;\xi))$, is $\mathcal{O}(1)$ for $n\rightarrow\infty$. This because $g_n(\xi_0)$ is $\mathcal{O}\left(a_n^{-1/2}\right)$ for $n\rightarrow\infty$ (by CLT from \citep{CSS20}), but $b(\xi_0,\xi)$ is a vector which doesn't depend on $n$. When the first-order condition is considered
\begin{equation*}
	0=\nabla_{\xi}g_n(\xi)^{\prime}Vg_n(\xi)\Big|_{\xi=\hat{\xi}_n}=-2\Gamma(\xi)^{\prime} V g_n(\xi)\Big|_{\xi=\hat{\xi}_n}
\end{equation*}
the Taylor expansion of $g_n(\xi)$ around $\xi_0$ is then performed, that is,
\begin{equation*}
	\begin{split}
		& 0=\Gamma(\hat{\xi}_n)^\prime V(g_n(\xi _0)-\Gamma_n (\hat{\xi}_n-\xi_0))\\
		\Leftrightarrow & \Gamma (\hat{\xi}_n)^\prime V \Gamma _n( \hat{\xi} _n - \xi _0) = \Gamma (\hat{\xi}_n)^\prime V g _n(\xi _0),
	\end{split}
\end{equation*}
where $\Gamma _n=\int_0^1\Gamma (u\xi _0+(1-u)\hat{\xi} _n)\,du$. We do not consider the Taylor expansion of $\Gamma (\xi)$ around $\xi_0$, because (from the left-hand side of the last equation)
\begin{equation*}
	\Gamma (\hat{\xi}_n)^\prime V g _n(\xi _0)=(\Gamma (\hat{\xi}_n)^\prime\pm\Gamma (\xi _0)^\prime) V g _n(\xi _0),
\end{equation*}
but, because $\Gamma(\xi)$ is Lipschitz continuous, it holds that
\begin{equation}
	\label{errortrue}
	\begin{split}
		&||\Gamma (\hat{\xi}_n)-\Gamma (\xi _0)||\leq C ||\hat{\xi}_n - \xi _0||\\
		(\hat{\xi}_n-\xi_0\overset{a.s}{\rightarrow}0)\Rightarrow&(\Gamma (\hat{\xi}_n)^\prime -\Gamma (\xi _0)^\prime) V g _n(\xi _0)= o\left(1\right) \cdot \mathcal{O}\left(a_n^{-1/2}\right) =o\left(a_n^{-1/2}\right),
	\end{split}
\end{equation}
so it is neglible with respect to $\Gamma (\xi _0) V g _n(\xi _0)=\mathcal{O}\left(a_n^{-1/2}\right)$.

Now, the situation is different, because $g^*_n(\xi^*_0)=g_n(\xi_0)+b(\xi_0,\xi^*_0)$ is not $\mathcal{O}\left(a_n^{-1/2}\right)$ for $n\rightarrow\infty$ anymore, because of the bias term which is $\mathcal{O}\left(1\right)$. This implies that the error term we would commit if we do not consider the Taylor expansion of $\Gamma^*(\xi)$ around $\xi^*_0$ would be
\begin{equation}
	\label{errorparametrisation}
	(\Gamma^*(\hat{\xi}^*_n)^\prime-\Gamma^*(\xi^*_0)^\prime) V g^*_n(\xi _0)=o(1)\cdot\mathcal{O}\left(1\right)=o\left(1\right),
\end{equation}
since $\Gamma^*(\xi)$ is continuous and $\hat{\xi}^*_n-\xi^*_0 \overset{a.s.}{\rightarrow}0$.

In our case, the first-order condition is considered
\begin{equation}
	\label{firstorderconditionparam}
	0=\nabla_{\xi}g^*_n(\xi)^{\prime}Vg^*_n(\xi)\Big|_{\xi=\hat{\xi}^*_n}=-2\Gamma^*(\xi)^{\prime} V g^*_n(\xi)\Big|_{\xi=\hat{\xi}^*_n}
\end{equation}
the Taylor expansion of $g^*_n(\xi)$ around $\xi^*_0$ is then performed, that is,
\begin{equation*}
	\begin{split}
		& 0=\Gamma^*(\hat{\xi}^*_n)^\prime V(g^*_n(\xi^*_0)-\Gamma^*_n(\hat{\xi}^*_n-\xi^*_0))\\
	\end{split}
\end{equation*}
where $\Gamma^*_n=\int_0^1\Gamma^*(u\xi^* _0+(1-u)\hat{\xi}^*_n)\,du$. Now, due to \eqref{errorparametrisation}, $\Gamma^* (\hat{\xi}^*_n)$ must be expanded around $\xi^*_0$ as well and obtain
\begin{equation}
	\label{secondorderconditionparam}
	\begin{split}
		&0=(\Gamma^* (\xi^*_0)^\prime + (D\Gamma^*_n( \hat{\xi}^*_n - \xi^*_0))^\prime) V (g^*_n(\xi^*_0)-\Gamma^*_n(\hat{\xi}^*_n-\xi^*_0))\\
		\Leftrightarrow&0= (\Gamma^*(\xi^*_0)^\prime+ (D\Gamma^*_n( \hat{\xi}^*_n - \xi^*_0))^\prime) V ( g_n(\xi_0)+b(\xi_0,\xi^*_0) -\Gamma^*_n(\hat{\xi}^*_n-\xi^*_0)),
	\end{split}
\end{equation}
where $D\Gamma^*_n$ is a $k\times q\times q$ tensor (it is the Hessian of $g^*_n(\xi^*)$ evaluate in the $k$ spatio-temporal lags). This product gives us 6 terms which have the following asymptotic behaviour
\begin{equation*}
	\begin{split}
		&\Gamma^*(\xi^*_0)^\prime V g_n(\xi_0) = \mathcal{O}\left( a_n^{-1/2}\right),\\
		&\Gamma^*(\xi^*_0)^\prime V b(\xi_0,\xi^*_0) = 0,\\
		&\Gamma^*(\xi^*_0)^\prime V \Gamma^*_n(\hat{\xi}^*_n-\xi^*_0) = \mathcal{O}\left( \norm{\hat{\xi}^*_n-\xi^*_0}\right),\\
		&(D\Gamma^*_n( \hat{\xi}^*_n - \xi^*_0))^\prime V g_n(\xi_0) = \mathcal{O}\left( a_n^{-1/2} \norm{\hat{\xi}^*_n-\xi^*_0}\right),\\
		&(D\Gamma^*_n( \hat{\xi}^*_n - \xi^*_0))^\prime V b(\xi_0,\xi^*_0) = \mathcal{O}\left( \norm{\hat{\xi}^*_n-\xi^*_0}\right),\\
		&(D\Gamma^*_n( \hat{\xi}^*_n - \xi^*_0))^\prime V \Gamma^*_n(\hat{\xi}^*_n-\xi^*_0) = \mathcal{O}\left( \norm{\hat{\xi}^*_n-\xi^*_0}^2\right).\\
	\end{split}
\end{equation*}
Please note that the second relationship follows from the first-order condition and the definition $g^*_n(\xi^*):=g_n(\xi_0)+b(\xi_0,\xi^*)$, where $\xi_0\in\Xi$ is the true parameter vector. Indeed
\begin{equation*}
	0=\Gamma^*(\hat{\xi}^*_n)^\prime Vg^*_n(\hat{\xi}^*_n)=\Gamma^*(\hat{\xi}^*_n)^\prime V (g_n(\xi_0)+b(\xi_0,\hat{\xi}^*_n)) \overset{a.s}{\rightarrow} \Gamma^*(\xi^*_0)^\prime Vb(\xi_0,\xi^*_0),
\end{equation*}
assumed the $\Gamma^*(\xi^*)$ and $b(\xi_0,\xi^*)$ are continuous. 

Coming back to Eq. \eqref{secondorderconditionparam}, the only three terms that are $\mathcal{O}\left( a_n^{-1/2}\right)$, once proved that $\hat{\xi}^*_n-\xi^*_0= \mathcal{O}\left( a_n^{-1/2}\right)$ are
\begin{equation*}
	\begin{split}
		&0=\Gamma^*(\xi^*_0)^\prime V g_n(\xi_0) - \Gamma^*(\xi^*_0)^\prime V \Gamma^*_n(\hat{\xi}^*_n-\xi^*_0) + (D\Gamma^*_n( \hat{\xi}^*_n - \xi^*_0))^\prime V b(\xi_0,\xi^*_0) + o\left( a_n^{-1/2} \right)\\
		\Leftrightarrow & \Gamma^*(\xi^*_0)^\prime V \Gamma^*_n(\hat{\xi}^*_n-\xi^*_0) - (D\Gamma^*_n( \hat{\xi}^*_n - \xi^*_0))^\prime V b(\xi_0,\xi^*_0) = \Gamma^*(\xi^*_0)^\prime V g_n(\xi_0)\\
		\Leftrightarrow & (\hat{\xi}^*_n-\xi^*_0)=G^{-1}_n\Gamma^*_n(\xi^*_0)^\prime V g_n(\xi_0),
	\end{split}
\end{equation*}
where $H_n$ is the linear operator defined as
\begin{equation*}
	\begin{split}
		G_n:&\R^q \longrightarrow \R^q\\
		&\xi^* \longrightarrow G_n \xi^*=(\Gamma^*(\xi^*)^\prime V \Gamma^*_n) \xi^* - (D\Gamma^*_n\,\xi^*)^\prime V b(\xi_0,\xi^*),
	\end{split}
\end{equation*}
where $\Gamma^*(\xi^*)$ is a $k\times q$ matrix and $D\Gamma^*(\xi^*)$ is a $k\times q \times q$ tensor. The thesis follows from the assumptions. 
\begin{flushright}
	$\Box$
\end{flushright}

\begin{Lemma}
	\label{Lemma1_3d}
	\upshape
	Let $\{ \tau_1, \dots, \tau_k\}\subset\R$ and $\{ \upsilon_1, \dots, \upsilon_k\}\subset\R^2$ be a finite set of temporal and spatial lags, and let $2\gamma^*(\tau,\upsilon;\xi^*)$, with $\xi^*\in\Xi^*$, be the sum of the temporal variogram and the parametrised family of the spatial variogram of the STOU and the MSTOU, respectively, defined by \eqref{STOU2-dimensionalreprvar} and \eqref{MSTOU2-dimensionalreprvar}. Then the following conditions hold for both the STOU and MSTOU, but for the latter $\alpha\neq5$ must be assumed.
	\begin{enumerate}[label=(C.\arabic*)]
		\item[$(C.1)$]
		For any $\epsilon >0$, there exists a $\delta >0$ such that 
		\begin{equation*}
			\inf\left\{ \sum_{i=1}^k (2\gamma^*(\tau_i,\upsilon_i;\xi^*_1) - 2\gamma^*(\tau_i,\upsilon_i;\xi^*_2))^2 : ||\xi^*_1-\xi^*_2||\geq \epsilon \right\} > \delta.
		\end{equation*}
		\item[$(C.2)$]
		\begin{enumerate}[label=(\roman*)]
			\item $\sup\{ 2\gamma^*(\tau,\upsilon;\xi^*) : (\tau,\upsilon)\in\R^2,\xi^*\in\Xi^* \}<\infty$.
			\item[\hspace{2.8em}(ii)] $2\gamma^*(\upsilon;\xi^*)$ has continuous partial derivatives respect to $\xi^*$ of order $2$. 
		\end{enumerate}
	\end{enumerate}
\end{Lemma}
\begin{proof}
	Same as Lemma \ref{Lemma1_2d}. Note that the rank condition on the matrix $\Gamma(\xi_0)$ is needed (see Theorem \ref{CLT}), so the number of lags $k$ must be at least $4$ for the STOU and $5$ for the MSTOU.
	\begin{flushright}
		$\Box$
	\end{flushright}
\end{proof}

\begin{Lemma}
	\label{Lemma2_3d}
	\upshape
	Let $2\gamma^*(\tau,\upsilon;\xi^*)$ be the sum of the STOU temporal and parametrised family of the spatial variogram defined in \eqref{STOU2-dimensionalreprvar}, where $\xi^*\in\Xi^*\subset\R_+^4$. Let $\xi^*_0:=(A_0,c_0, Var(\Lambda^{\prime})_0,\kappa_{1_0})\in\Xi^*\subset\R_+^4$ be the exact value of the parameter vector of $2\gamma^*(\tau,\upsilon;\xi^*)$. Let $\Gamma^*(\xi^*_0)$ be the matrix with columns equal to the derivatives of $2\gamma^*(\tau,\upsilon;\xi^*)$ with respect the parameters calculated on the $k$ lags $\{(\tau_1,\upsilon_1), \dots, (\tau_k,\upsilon_k)\}\subset\R^3$. If $k\geq4$, then the matrix $\Gamma^*(\xi^*_0)$ has rank 4. 
	
	Let $2\gamma(\tau,\upsilon;\xi^*)$ be the sum of the STOU temporal and parametrised family of the spatial variogram defined in \eqref{MSTOU2-dimensionalreprvar}, where $\xi^*\in\Xi^*\subset(3,\infty)\times\R^5_+$. Let $\xi^*_0 := (\alpha_0, \beta_0, c_0, Var(\Lambda^{\prime})_0,\kappa_{1_0},\kappa_{2_0}) \in\Xi^*\subset (3,\infty)\times\R^5_+$ be the exact value of $2^*\gamma(\tau,\upsilon;\xi^*)$. If $k\geq 6$, then the matrix $\Gamma^*(\xi^*_0)$ has rank 6.
\end{Lemma}
\begin{proof}
	It follows from the derivatives $2\gamma^*(\tau,\upsilon;\xi^*)$, for both the STOU and MSTOU.
	\begin{flushright}
		$\Box$
	\end{flushright}
\end{proof}

\begin{Lemma}
	\label{Lemma3_3d}
	\upshape
	Let $\textbf{X}$ defined in \eqref{def:X}, with $\textbf{Z}$ be either the STOU \eqref{def:stou} or MSTOU \eqref{def:mstou}, and let $(\gamma,\sigma^2,\nu,\pi)$ its characteristic quadruplet. If $\Lambda^\prime$ has zero mean and finite moments of order $4+2\eta$ with $\eta>0$, it holds that $\mathbb{E}\left[ |Z_t(x)|^{2+\eta} \right]<\infty$ and $\mathbb{E}\left[ ||X_t(x)||^{2+\eta} \right]<\infty$.
\end{Lemma}
\begin{proof}
	This result follows from Proposition \ref{inheritancee:X}. Let $r\in[2,\infty)$, then it holds that $f\in L^r(H\times\R^3,\Pi)$, where $\Pi=\pi \, \otimes\, dtdx$ defined in section \ref{sec:2.1}, for both the STOU and MSTOU. Regarding the STOU, the following calculations can be performed.
	\begin{equation*}
		\begin{split}			
			\int_{A_t(x)} \left(e^{-A(t-s)}\right)^r \, d\xi ds & = \frac{\left(\Gamma\left( \frac{1}{2} \right)c \right)^2}{\Gamma\left( 2 \right)} e^{-Art} \int_{-\infty}^t e^{Ars}s^d \, ds \\
			& = \frac{\left(\Gamma\left( \frac{1}{2} \right)c \right)^2}{\Gamma\left( 2 \right)} e^{-Art} \left( \frac{s^2 e^{Ars}}{Ar}\Bigg|_{-\infty}^t-\frac{2}{Ar} \int_{-\infty}^t e^{Ars}s \, ds \right)<\infty,
		\end{split}
	\end{equation*}
	since $\int_{-\infty}^t e^{Ars} \, ds=\frac{e^{Art}}{Ar}$. Note that $f\in L^r(H\times\R^3,\Pi)$ holds also for the MSTOU. Indeed, it is possible to perform the following calculations.
	\begin{equation*}
		\begin{split}
			& \int_H \int_{A_t(x)} \left( e^{-A(t-s)} \right)^r \frac{\beta^{\alpha}}{\Gamma(\alpha)}A^{\alpha-1}e^{-\beta A} \, d\xi ds \pi(dA) \\
			& = \frac{(\Gamma(\frac{1}{2})c)^2}{\Gamma(2)} \int_0^{\infty} e^{-rAt} \frac{\beta^{\alpha}}{\Gamma(\alpha)} A^{\alpha-1} e^{-\beta A} \left(\int_{-\infty}^t e^{rAs} s^2 \,ds \right) \, dA\\
			& = cost. \frac{\beta^{\alpha}}{\Gamma(\alpha)} \int_0^{\infty} e^{-rAt} A^{\alpha-1} e^{-\beta A} \frac{e^{Art}}{rA}\left(t^2  + \sum_{i=1}^2 (-1)^i\frac{2\cdot \cdot \cdot(2-i+1)}{(rA)^i}t^{2-i}\right) \,dA\\
			& = \frac{(\Gamma(\frac{1}{2})c)^2 \beta^{\alpha}}{\Gamma(2)\Gamma(\alpha)r}\left( \frac{\Gamma(\alpha-1)}{\beta^{\alpha-1}}t^2 + \sum_{i=1}^2 (-1)^i \frac{2\cdot \cdot \cdot(2-i+1)}{r^i} \frac{\Gamma(\alpha-i-1)}{\beta^{\alpha-i-1}} t^{2-i} \right)<\infty.
		\end{split}
	\end{equation*}
	The thesis follows by applying \ref{inheritancee:X}.
	\begin{flushright}
		$\Box$
	\end{flushright}
\end{proof}

\noindent\textbf{Proof of Corollary \ref{CLT2dtrue}}
Under Assumption \ref{asymptotic:parameters}, if $\kappa_{1,min}>\max\left\{\norm{\upsilon_i} : 1\leq i\leq k \right\}$, where $[\kappa_{1,min},\kappa_{1,max}]$ is the assumed compact set in which $\kappa_1$ lies, then the function
\begin{equation*}
	\left( 1-\frac{\norm{\upsilon} }{\kappa_1} \right)^2_+
\end{equation*}
is $C^2$. The thesis follows now for the same arguments of Corollary \ref{CLT1d}.
\begin{flushright}
	$\square$
\end{flushright}

\subsection*{Proofs of Sect. \ref{sec:4.3}}
\noindent\textbf{Proof of Corollary \ref{corollary1}} It follows from the multivaraite delta method.
\begin{flushright}
	$\Box$
\end{flushright}

\noindent\textbf{Proof of Corollary \ref{corollary2}} Same as Corollary \ref{corollary1}.
\begin{flushright}
	$\Box$
\end{flushright}

\bibliographystyle{unsrtnat}
\bibliography{bibliography}  






\end{document}